\documentclass[aps,prb,reprint,superscriptaddress,nofootinbib]{revtex4-2}

\usepackage{amsmath,amssymb,bm}
\usepackage{graphicx}
\usepackage{hyperref}
\hypersetup{
    colorlinks=true,
    citecolor=blue,
    linkcolor=blue,
    urlcolor=blue
}

\newcommand{\ket}[1]{\lvert #1\rangle}
\newcommand{\bra}[1]{\langle #1\rvert}

\newcommand{\hc}{\mathrm{H.c.}}
\newcommand{\Qop}{\mathcal{Q}}

\begin{document}

\title{Berezinskii--Kosterlitz--Thouless quantum criticality in a
superconducting circuit-QED architecture}

\author{Nabaneet Sharma}
\email[Contact author: ]{nabaneets@gmail.com}
\affiliation{School of Physical Sciences,
Indian Association for the Cultivation of Science,
Kolkata 700032, India}

\author{Bimalendu Deb}
\email[Contact author: ]{bimalendu.deb@tcgcrest.org}
\affiliation{Centre for Quantum Engineering,
Research and Education (CQuERE), TCG CREST,
Salt Lake, Kolkata 700091, India}

\date{\today}

\begin{abstract}
We theoretically demonstrate a route to a Berezinskii--Kosterlitz--Thouless (BKT) quantum criticality in a one-dimensional multiconnected Jaynes--Cummings lattice on a superconducting circuit-QED platform. We further show how the approach to this instability can be controlled using quarton-ring modulators (QRMs). At resonance, the quarton-mediated interaction gives rise to repulsive cross-Kerr coupling and coherent two-photon exchange. Projection onto the lower-polariton manifold yields an interacting model with occupation-dependent hopping, dressed density repulsion, and two-polariton transfer. At unit filling, within the single-component regime, the low-energy physics is described by a commensurate sine-Gordon theory with the critical infrared Luttinger parameter $K=2$. A strong-coupling analysis reveals how interference between single-polariton and pair-transfer processes can enhance the insulating charge gap. Our exact-diagonalization results for the projected model show a systematic shift of the finite-size pseudocritical boundary with increasing QRM interaction strength, with pair exchange contributing substantially to this shift. Our findings suggest a route to controlling BKT quantum criticality through engineered nonlinear interactions in superconducting polariton lattices.
\end{abstract}

\maketitle

\section{Introduction}
\label{sec:introduction}

The Jaynes--Cummings (JC) model provides a starting point for understanding the interaction of a quantized electromagnetic mode with a two-level system \cite{JaynesCummings1963}. In circuit quantum electrodynamics (circuit QED), superconducting qubits coupled to microwave resonators have made this quantum phenomenon accessible in a solid-state setting. Strong light--matter coupling, the anharmonic JC excitation ladder, and photon-number-resolved spectroscopy have all been demonstrated experimentally \cite{BlaisCQED2004,WallraffCQED2004,BlaisQIP2007,KochTransmon2007,SchusterPhotonNumber2007,FinkJCLadder2008}. The ability to engineer resonator frequencies, Josephson nonlinearities, and couplings between circuit elements has since made these devices useful for studying quantum many-body problems with microwave photons \cite{NiggBlackBox2012,BlaisRMP2021,HouckSimulator2012}.

When JC units are arranged on a lattice, excitation transport competes with the effective repulsion produced by the local light--matter interaction. Early works on coupled cavities predicted photon-blockade-driven Mott phases and established the Jaynes--Cummings--Hubbard model as a setting for exploring the localization of interacting polaritons \cite{HartmannPolaritons2006,GreentreeLightQPT2006,AngelakisPhotonBlockade2007,HartmannPlenio2007,RossiniFazio2007,HohenadlerMott2012}. Subsequent studies developed its phase structure, critical behavior, and experimental prospects \cite{AichhornSolidLight2008,KochLeHur2009,SchmidtBlatter2009,HohenadlerCritical2011,SchmidtKoch2013,CarusottoCiuti2013,HartmannReview2016,NohAngelakis2017,HwangPlenio2016}. Experiments with superconducting cavity arrays have also revealed driven-dissipative phase transitions and strongly correlated photonic states \cite{Raftery2014,Fitzpatrick2017,MaMott2019}. These advances give a practical basis for investigating how additional engineered interactions reshape collective polariton behavior.

In one spatial dimension, the transition between a gapless bosonic liquid and a commensurate insulating phase can belong to the Berezinskii--Kosterlitz--Thouless (BKT) universality class. Its origin lies in the theory of two-dimensional classical systems with a continuous phase degree of freedom. In the classical XY model, thermal fluctuations prevent long-range phase order associated with the usual $U(1)$ symmetry breaking at finite temperature, while the low-temperature regime exhibits algebraically decaying correlations. Vortices of opposite circulation remain bound in this regime. Their unbinding and proliferation destroy quasi-long-range order as the temperature rises, producing a transition with an essential singularity and a characteristic renormalization of the phase stiffness \cite{Berezinskii1971,KosterlitzThouless1972,KosterlitzThouless1973,Kosterlitz1974}. The associated loss of coherence and appearance of free vortices have been observed in two-dimensional ultracold atomic gases \cite{Hadzibabic2006}.

The quantum counterpart of the thermal BKT transition occurs in a one-dimensional interacting system at zero temperature. Imaginary time supplies the second coordinate in its long-wavelength Euclidean description, and quantum phase slips appear as vortex-like events in the resulting space--time plane. These events are the relevant topological defects even though the physical chain has only one spatial dimension \cite{Berezinskii1972,GiamarchiBook2003}. The gapless phase is described by a Luttinger liquid, whose density and phase fluctuations exhibit power-law correlations \cite{LiebLiniger1963,HaldaneHarmonic1981,HaldaneLuttinger1981,Cazalilla2004,CazalillaRMP2011,GiamarchiSchulz1989}. At integer filling, the lattice permits a commensurate umklapp process, represented by $\cos(2\phi)$ in the single-component sine-Gordon theory, where $\phi$ is the bosonized field describing long-wavelength polariton-density fluctuations. Its scaling dimension is $K$, the Luttinger parameter, and the critical infrared value is $K=2$. Once a commensurate perturbation becomes relevant, the density field is pinned and a gap opens for adding or removing a particle. The gap develops through an essential singularity, and marginal operators lead to unusually slow logarithmic finite-size corrections \cite{GiamarchiBook2003,KashurnikovSvistunov1996,Kosterlitz1974,ThammBKT2025}.

Quantum BKT physics has been examined in several one-dimensional bosonic lattice settings, from the Bose--Hubbard chain to models with extended interactions and competing insulating orders \cite{Fisher1989,Jaksch1998,KuhnerMonien1998,KuhnerWhiteMonien2000,DallaTorre2006,Berg2008}. The broader development of this subject includes studies of disorder and of the difficulties encountered when extracting critical properties from finite systems \cite{Pai1996,Gros1996,ElstnerMonien1999,KashurnikovSvistunov1996}. Experiments with ultracold atoms have provided complementary evidence: the superfluid--Mott transition was observed in optical lattices, and one-dimensional gases subsequently allowed spectroscopy of the insulating regime and the observation of a commensurate sine-Gordon pinning transition \cite{Greiner2002,Stoferle2004,Haller2010}. These results establish the wider relevance of BKT criticality to lattice bosons and provide useful benchmarks for the polaritonic problem considered here.

The multiconnected Jaynes--Cummings (MCJC) lattice offers a different microscopic route to the same class of collective behavior. Each qubit interacts with resonators on either side, and the ratio $g_l/g_r$ of the left (intercell) to the right (local) qubit--resonator coupling ($g_l$ and $g_r$, respectively) controls the motion of the dressed excitations. Earlier analyses found a commensurate localization transition in the one-dimensional MCJC chain upon changing this ratio \cite{SeoTianMCJC2015,XueMCJC2017}. Interactions directly connecting neighboring cavities offer another way to influence the polariton liquid. Cross-Kerr nonlinearities have been proposed as a means of producing correlated photonic phases, and experiments on coupled resonators have shown that nonlinear intermode interactions can compete with photon delocalization \cite{JinPhotonSolid2013,JinCrossKerr2014,Collodo2019}. In the MCJC setting, engineered cross-Kerr coupling has also been used to control the correlations of a polaritonic Luttinger liquid \cite{SharmaCrossKerr2026}.

Circuit QED is particularly well suited to simulating quantum many-body physics because the intermode nonlinearity can be designed at the circuit level. Artificial-atom-mediated interactions, Josephson couplers, and tunable resonator connections have furnished several routes to nonlinear photon--photon coupling \cite{HuTian2011,BialczakCoupler2011,HoiCrossKerr2013,HollandCrossKerr2015,KafriCoupler2017,MiyanagaCoupler2021}. Of special interest is the quarton, whose Josephson potential can suppress leading linear inductive coupling while generating a positive quartic interaction \cite{YeQuarton2021,ChappleCrossKerr2025}. A recent experiment using a gradiometric quarton coupler demonstrated a cross-Kerr rate of $\chi/2\pi\simeq366~\mathrm{MHz}$ between a qubit-like mode and a nearly linear resonator-like mode, together with strong suppression of the latter's self-Kerr nonlinearity \cite{YeQuartonExperiment2025}. Independently, tunneling spectroscopy in superconducting circuit lattices has resolved particle and hole excitations of strongly interacting photonic systems \cite{DuTunneling2025}. These experiments motivate us to explore quantum BKT physics in a superconducting circuit QED platform.

Here we consider an MCJC chain in which neighboring resonators are linked by quarton-ring modulators (QRMs). At equal resonator frequencies, the number-conserving part of the quartic interaction contains repulsive cross-Kerr coupling and coherent two-photon exchange. Both processes survive upon projection onto the lower-polariton manifold, where the JC ladder produces occupation-dependent single-polariton hopping. The resonant pair term deserves particular attention because its matrix elements must be obtained by directly projecting the two-photon operator. In the gapless regime continuously connected to the ordinary MCJC liquid, the QRM modifies the phase and density stiffness parameters of a single-component Luttinger theory. The forward-scattering component of the repulsive interaction gives a positive contribution to the density stiffness, while positive pair exchange gives a negative leading smooth contribution to the phase stiffness about the stable uniform-phase background. These contributions favor a reduction of $K$. At one excitation per JC cell, the commensurate $\cos(2\phi)$ perturbation is already permitted by lattice translation symmetry. The nonlinear coupler changes the conditions under which this perturbation becomes relevant, while the single-component theory retains the $K=2$ criterion.

In this work, we derive the resonant QRM interaction and its direct lower-polariton projection, retaining the full JC onsite spectrum, occupation-dependent hopping, dressed density repulsion, and coherent two-polariton transfer. Bosonization connects the projected Hamiltonian to the commensurate sine-Gordon theory. On the insulating side, a second-order strong-coupling calculation identifies a positive interference contribution to the charge gap from the competition between single and pair transfer, both with and without virtual upper-polariton states. We express the intercell coupling $g_l$ and the QRM interaction strength $V$ (one quarter of the photon cross-Kerr coefficient) in units of the lower-polariton onsite charging energy $U=(2-\sqrt{2})g_r$. Independent calculations with both polariton branches confirm the suppression of the structure-factor estimator $K_S(L)$; this trend is also supported by the phase and density response coefficients. The suppression persists at the symmetric MCJC point $g_l=g_r$, where the largest sampled $K_S$ on the $g_l\leq g_r$ side falls below two for $L=6,8$ at $V/U=0.06$. To investigate the tunability on larger rings, we locate finite-size pseudocritical boundaries from $K_S(L)=2$ within the projected model. For $L=12$, the corresponding intercell coupling $g_l/U$ increases by approximately $52.9\%$ between $V/U=0$ and $0.06$. The absolute pseudocritical couplings differ in the two models, and the numerical analysis is restricted to finite-size diagnostics.

\section{Quarton-coupled MCJC lattice}
\label{sec:model}

\begin{figure*}[t]
    \centering
    \includegraphics[width=0.82\textwidth]{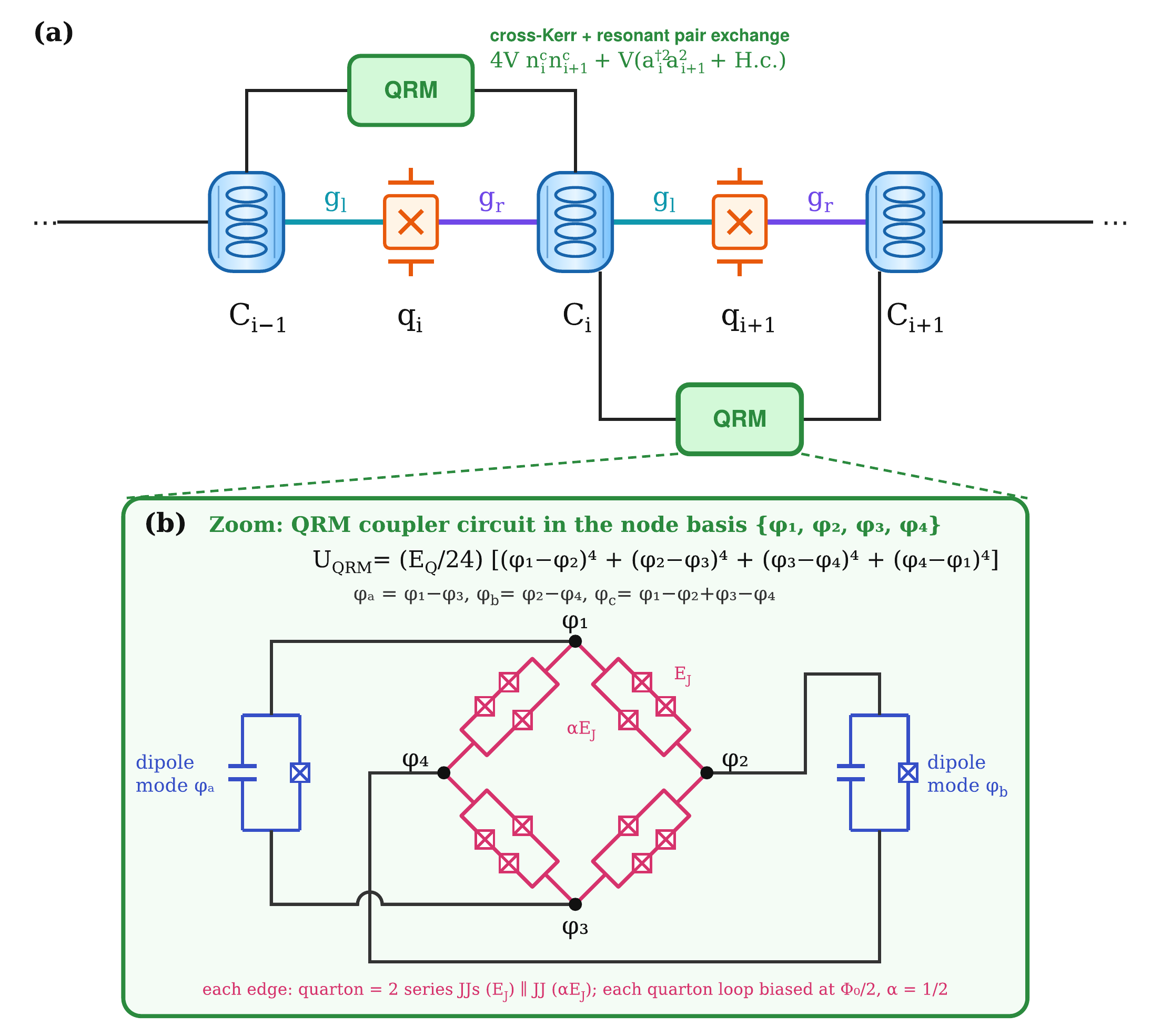}
    \caption{
    (a) Schematic of the one-dimensional multiconnected
    Jaynes--Cummings (MCJC) lattice with quarton-ring
    modulators (QRMs) coupling neighboring resonator
    modes. The stronger qubit--resonator coupling $g_r$
    defines local Jaynes--Cummings cells, while $g_l$
    couples the cavity component of one cell to the
    qubit component of the next. The QRMs generate
    repulsive cross-Kerr interactions and resonant
    coherent two-photon exchange between neighboring
    cavities.
    (b) Enlarged schematic of the symmetric four-quarton
    ring, adapted from Ref.~\cite{YeQuarton2021}.
    Each quarton branch contains two identical Josephson
    junctions in series and a parallel junction of
    Josephson energy $\alpha E_J$, with
    $\alpha=1/2$ and a half-flux-quantum bias
    $\Phi_{\mathrm{ext}}=\Phi_0/2$.
    The two differential dipole coordinates are
    $\varphi_a=\varphi_1-\varphi_3$ and
    $\varphi_b=\varphi_2-\varphi_4$, while
    $\varphi_c=\varphi_1-\varphi_2+\varphi_3-\varphi_4$
    denotes the additional QRM mode, assumed to be
    outside the retained low-energy sector.
    The local self-Kerr contributions are assumed
    compensated to quartic order, as discussed in
    Supplemental Material, Sec.~S1.C.
    All resonator frequencies and coupling parameters
    refer to the calibrated effective circuit.
    }
    \label{fig:qrm_mcjc_circuit}
\end{figure*}

We consider the one-dimensional MCJC lattice~\cite{XueMCJC2017} supplemented by quarton-ring modulators (QRMs) coupling neighboring resonators. We set $\hbar=1$ and use periodic boundary conditions. We define the local JC cells using the qubit--resonator coupling $g_r$, with the primary hopping scans restricted to $g_l\leq g_r$. The MCJC Hamiltonian, as schematically illustrated in Fig.~\ref{fig:qrm_mcjc_circuit}(a), is
\begin{equation}
    H_{\rm MCJC}=H_0+H_r+H_l ,
    \label{eq:H_MCJC}
\end{equation}
with
\begin{align}
    H_0
    &=
    \sum_i
    \left(
        \omega_c a_i^\dagger a_i
        +
        \omega_q\sigma_i^+\sigma_i^-
    \right),
    \label{eq:H0_micro}
    \\
    H_r
    &=
    g_r
    \sum_i
    \left(
        \sigma_i^+a_i
        +
        a_i^\dagger\sigma_i^-
    \right),
    \label{eq:Hr_micro}
    \\
    H_l
    &=
    g_l
    \sum_i
    \left(
        \sigma_{i+1}^+a_i
        +
        a_i^\dagger\sigma_{i+1}^-
    \right).
    \label{eq:Hl_micro}
\end{align}
Here $a_i$ annihilates a photon in resonator $i$ and $\sigma_i^\pm$ act on its local qubit. The intercell link transfers excitations between the cavity of cell $i$ and the qubit of cell $i+1$. We work at resonance,
\begin{equation}
    \omega_q=\omega_c\equiv\omega .
    \label{eq:resonance}
\end{equation}

The QRM symmetry eliminates the leading linear inductive coupling and odd quartic mixing terms, leaving a two-mode contribution proportional to
\begin{equation}
    \varphi_i^2\varphi_{i+1}^2
\end{equation}
\cite{YeQuarton2021}. The circuit expansion with quantization and the rotating-wave approximation (RWA) is given in Supplemental Material, Sec.~S1. The QRM also generates positive local quartic terms $\varphi_i^4$. We assume these are canceled to quartic order by independent negative-Kerr Josephson elements, following Ref.~\cite{YeQuarton2021}; the uniform-lattice cancellation condition is derived in Supplemental Material, Sec.~S1.C. The quadratic inductive contributions and single-mode shifts are absorbed into the calibrated resonator frequencies and couplings, with resonance restored by tuning the qubits. Residual higher-order nonlinearities and parasitic couplings are neglected. Writing $\varphi_i=\varphi_{{\rm zpf},i}(a_i+a_i^\dagger)$ and retaining number-conserving terms gives
\begin{equation}
    H_{\rm QRM}
    =
    \sum_i
    \left[
        4V\,n_i^c n_{i+1}^c
        +
        V
        \left(
            a_i^{\dagger2}a_{i+1}^{2}
            +
            a_i^{2}a_{i+1}^{\dagger2}
        \right)
    \right],
    \label{eq:H_QRM_micro}
\end{equation}
up to constants and calibrated single-mode shifts, with
\begin{equation}
    n_i^c=a_i^\dagger a_i,
    \qquad
    V=\frac{\chi_Q}{4}>0 ,
    \label{eq:V_definition}
\end{equation}
where $\chi_Q$ is the conventional QRM cross-Kerr
coefficient.

In the interaction picture, the pair-transfer term obeys
\begin{equation}
    a_i^{\dagger2}a_{i+1}^{2}
    \longrightarrow
    e^{2i(\omega_i-\omega_{i+1})t}
    a_i^{\dagger2}a_{i+1}^{2}.
    \label{eq:pair_rotating}
\end{equation}
The pair-transfer term is therefore secular at equal resonator frequencies.

The microscopic Hamiltonian is
\begin{equation}
    H_{\rm micro}
    =
    H_{\rm MCJC}+H_{\rm QRM}.
    \label{eq:H_micro}
\end{equation}
It preserves the total excitation number
\begin{equation}
    \mathcal N
    =
    \sum_i
    \left(
        a_i^\dagger a_i
        +
        \sigma_i^+\sigma_i^-
    \right),
    \qquad
    [H_{\rm micro},\mathcal N]=0.
    \label{eq:N_micro}
\end{equation}

\section{Lower-polariton projection}
\label{sec:projection}

To facilitate the continuum reduction, we project Eq.~\eqref{eq:H_micro} onto the local lower-polariton manifold associated with $g_r$. The local eigenstates and projected operators are derived in Supplemental Material, Sec.~S2. For a resonant JC cell,
\begin{equation}
    \ket{n,-}
    =
    \frac{
        \ket{n,g}-\ket{n-1,e}
    }{\sqrt2},
    \qquad n\ge1,
    \label{eq:LP_states}
\end{equation}
with energies
\begin{equation}
    E_{n,-}
    =
    n\omega-g_r\sqrt n .
    \label{eq:LP_energies}
\end{equation}
We denote
\begin{equation}
    \ket{0}\equiv\ket{0,g},
    \qquad
    \ket{n}\equiv\ket{n,-}
    \quad(n\ge1),
\end{equation}
and introduce the Hubbard operators
\begin{equation}
    X_i^{nm}=\ket{n}_i\bra{m},
    \qquad
    N_i=\sum_{n\ge0}nX_i^{nn}.
    \label{eq:Hubbard_N}
\end{equation}
The local projector is
\begin{equation}
    P_{-,i}
    =
    \ket{0}_i\bra{0}
    +
    \sum_{n\ge1}
    \ket{n,-}_i\bra{n,-},
\end{equation}
and the many-body projector is
$P_-=\prod_iP_{-,i}$.

Projecting an isolated JC cell directly gives
\begin{equation}
    P_-H_{{\rm JC},i}P_-
    =
    \omega N_i-g_r\sqrt{N_i}.
\end{equation}
At fixed $N_{\rm tot}=\sum_iN_i$, subtracting $(\omega-g_r)N_{\rm tot}$ gives the exact lower-branch onsite spectrum
\begin{equation}
    \varepsilon_n
    =
    g_r(n-\sqrt n),
    \label{eq:epsilon_n}
\end{equation}
and therefore
\begin{equation}
    H_{\rm loc}^{\rm LP}
    =
    g_r
    \sum_i
    \left(
        N_i-\sqrt{N_i}
    \right).
    \label{eq:Hloc_LP}
\end{equation}
The two-polariton charging scale is
\begin{equation}
    U
    =
    \varepsilon_2+\varepsilon_0-2\varepsilon_1
    =
    (2-\sqrt2)g_r ,
    \label{eq:U_definition}
\end{equation}
which we use as the energy unit.

The projected photon and qubit lowering operators are
\begin{align}
    P_-a_iP_-
    &=
    \sum_{n\ge1}
    t_nX_i^{n-1,n},
    \label{eq:projected_a}
    \\
    P_-\sigma_i^-P_-
    &=
    -
    \sum_{n\ge1}
    k_nX_i^{n-1,n},
    \label{eq:projected_sigma}
\end{align}
where
\begin{equation}
    t_1=\frac1{\sqrt2},
    \qquad
    t_{n\ge2}
    =
    \frac{\sqrt n+\sqrt{n-1}}{2},
    \label{eq:t_n}
\end{equation}
and
\begin{equation}
    k_1=\frac1{\sqrt2},
    \qquad
    k_{n\ge2}=\frac12.
    \label{eq:k_n}
\end{equation}
Projecting the weak MCJC link gives
\begin{equation}
    H_{\rm hop}^{\rm LP}
    =
    -g_l
    \sum_i
    \sum_{\substack{m\ge1\\n\ge0}}
    t_mk_{n+1}
    \left(
        X_i^{m-1,m}
        X_{i+1}^{n+1,n}
        +
        \hc
    \right).
    \label{eq:Hhop_LP}
\end{equation}
The single-polariton transfer is thus occupation dependent.

The projected photon number is
\begin{equation}
    P_-a_i^\dagger a_iP_-
    =
    N_i-\frac12+\frac12P_{0,i},
    \qquad
    P_{0,i}=X_i^{00}.
    \label{eq:projected_photon_number}
\end{equation}
It is convenient to define
\begin{equation}
    \Qop_i
    =
    2N_i-1+P_{0,i},
    \label{eq:Q_operator}
\end{equation}
so that
\begin{equation}
    H_Q^{\rm LP}
    =
    V
    \sum_i
    \Qop_i\Qop_{i+1}.
    \label{eq:HQ_LP}
\end{equation}
Its local eigenvalues,
\begin{equation}
    \Qop(0)=0,
    \qquad
    \Qop(n)=2n-1
    \quad(n\ge1),
\end{equation}
differ from those of a conventional density interaction $VN_iN_{i+1}$.

For resonant pair transfer, define ($n\geq2$, with $\ket{0,-}\equiv\ket{0,g}$)
\begin{equation}
    q_n
    =
    \bra{n-2,-}a^2\ket{n,-},
    \label{eq:q_definition}
\end{equation}
one obtains
\begin{equation}
    q_2=1,
    \qquad
    q_{n\ge3}
    =
    \frac{
        \sqrt{n(n-1)}
        +
        \sqrt{(n-1)(n-2)}
    }{2}.
    \label{eq:q_n}
\end{equation}
The projected pair-transfer Hamiltonian is then
\begin{equation}
    H_{\rm pair}^{\rm LP}
    =
    V
    \sum_i
    \sum_{\substack{m\ge2\\n\ge0}}
    q_mq_{n+2}
    \left(
        X_i^{m-2,m}
        X_{i+1}^{n+2,n}
        +
        \hc
    \right).
    \label{eq:Hpair_LP}
\end{equation}
In particular,
\begin{equation}
    \bra{0,2}
    H_{\rm pair}^{\rm LP}
    \ket{2,0}
    =
    V.
\end{equation}
The direct projection matters because
\begin{equation}
    P_-a^2P_-
    \neq
    (P_-aP_-)^2,
    \label{eq:direct_pair_projection}
\end{equation}
or $q_n\neq t_nt_{n-1}$: sequential projections incorrectly discard the intermediate upper-branch component.

Combining the four contributions gives
\begin{equation}
    H_{\rm LP}
    =
    H_{\rm loc}^{\rm LP}
    +
    H_{\rm hop}^{\rm LP}
    +
    H_Q^{\rm LP}
    +
    H_{\rm pair}^{\rm LP}.
    \label{eq:HLP_final}
\end{equation}
It obeys
\begin{equation}
    [H_{\rm LP},N_{\rm tot}]=0,
    \qquad
    N_{\rm tot}=\sum_iN_i,
\end{equation}
and is translationally invariant by one JC cell.

Up to the number-linear reference energy, Eq.~\eqref{eq:HLP_final} is the direct projection $P_-H_{\rm micro}P_-$, retaining the full lower-branch JC spectrum and noncanonical transport and density operators. The local projection is best controlled in the strongly asymmetric MCJC limit~\cite{XueMCJC2017}; virtual upper-branch processes can renormalize collective observables at comparable couplings. Its numerical accuracy and perturbative corrections are examined in Supplemental Material, Secs.~S8.A--S8.D.

\section{Continuum limit and commensurate BKT instability}
\label{sec:low_energy}

We obtain the long-wavelength description from Eq.~\eqref{eq:HLP_final}, assuming one hydrodynamic mode associated with $N_{\rm tot}$ in the gapless regime connected to the ordinary MCJC liquid. One JC cell is the translation unit. This assumption does not exclude other low-energy structures elsewhere in parameter space.

We introduce conjugate fields $\phi(x)$ and $\theta(x)$
satisfying
\begin{equation}
    [\phi(x'),\partial_x\theta(x)]
    =
    i\pi\delta(x'-x).
    \label{eq:bosonization_commutator}
\end{equation}
Writing $x_i=ia$, with $a$ the JC-cell spacing, the
polariton density has the harmonic-fluid expansion
\begin{equation}
    \rho(x)
    =
    \rho_0
    -
    \frac{1}{\pi}\partial_x\phi
    +
    \sum_{p\geq1}
    A_p
    \cos\!\left[
        2p(\pi\rho_0x-\phi)
    \right]
    +\ldots .
    \label{eq:density_bosonization}
\end{equation}
With these conventions, $[N_{\rm tot},e^{iq\theta}]=-q e^{iq\theta}$, so charge-one and charge-two operators carry vertices $e^{i\theta}$ and $e^{2i\theta}$, respectively. The JC matrix elements enter nonuniversal matching amplitudes.

\begin{figure*}[t]
    \centering
    \includegraphics[width=0.98\textwidth]{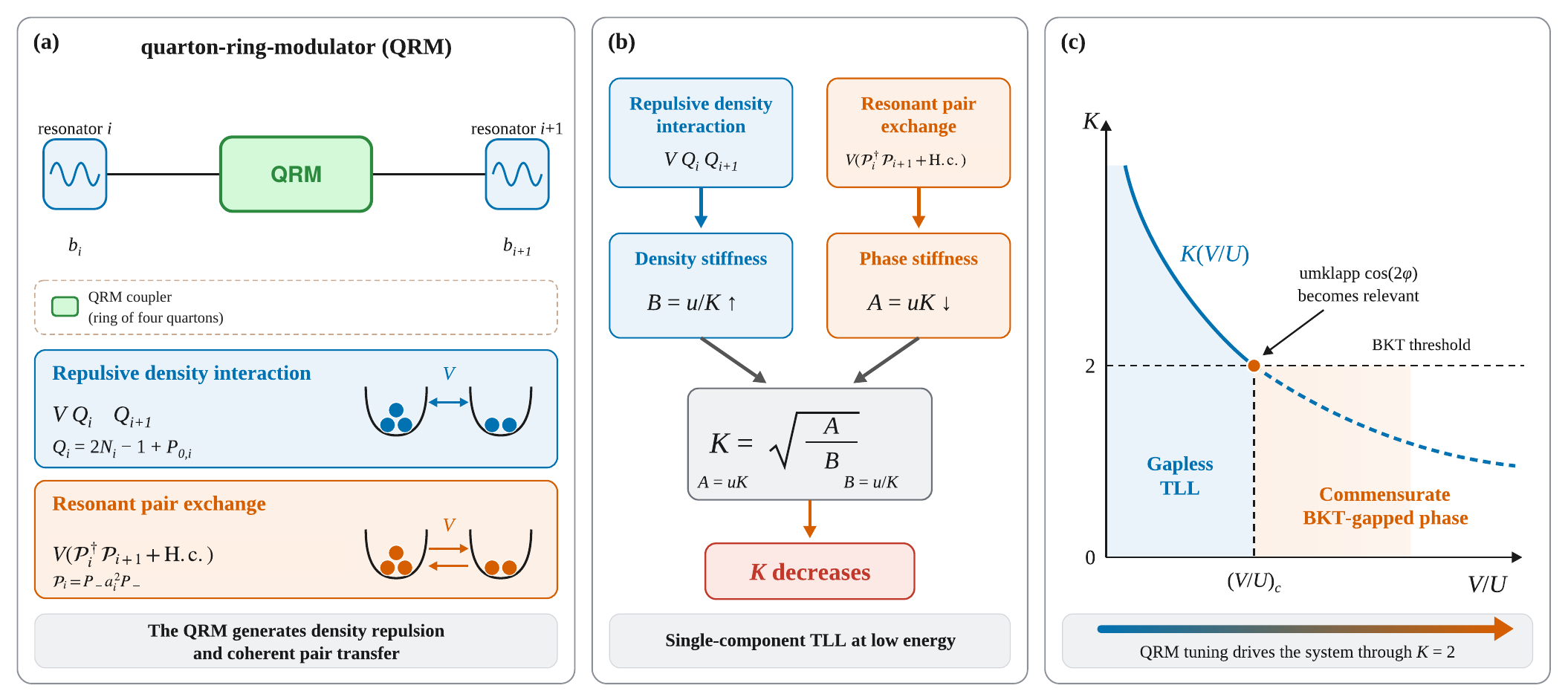}
    \caption{
    Schematic mechanism for quarton control of the
    Berezinskii--Kosterlitz--Thouless (BKT) instability.
    (a) A QRM coupling neighboring resonator modes
    generates two number-conserving nonlinear processes
    at resonance: a repulsive density interaction
    $VQ_iQ_{i+1}$ and coherent two-polariton transfer
    $V(\mathcal{P}_i^\dagger\mathcal{P}_{i+1}
    +\mathrm{H.c.})$.
    Here $Q_i=2N_i-1+P_{0,i}$ is the projected
    density operator and
    $\mathcal{P}_i=P_-a_i^2P_-$ denotes the directly
    projected two-photon annihilation operator.
    (b) In the ordinary single-component liquid,
    the identified forward-scattering density
    contribution increases $B=u/K$, while the
    leading smooth positive pair-transfer contribution
    reduces $A=uK$ about the uniform-phase background.
    Here $u$ is the sound velocity, whereas $U$ is the
    onsite charging energy defined in Eq.~\eqref{eq:U_definition}.
    At fixed matching amplitudes, both favor a
    decrease of $K=\sqrt{A/B}$. Additional
    short-distance contributions renormalize the
    full stiffnesses.
    (c) Schematic evolution toward the commensurate
    BKT transition with increasing QRM strength
    $V/U$ at fixed MCJC coupling ratio.
    The critical infrared Luttinger parameter
    approached from the gapless side is $K=2$.
    On the insulating side, the relevant
    $\cos(2\phi)$ perturbation pins the density
    field and opens a commensurate charge gap.
    The dashed continuation into the gapped phase is
    purely schematic, where an infrared Luttinger
    parameter is no longer defined.
    }
    \label{fig:low_energy_BKT}
\end{figure*}

Figure~\ref{fig:low_energy_BKT} summarizes the mechanism; the continuum matching, stability analysis and scaling derivations are given in Supplemental Material, Sec.~S3.

\subsection{Gaussian continuum limit}
\label{subsec:gaussian_continuum}

The smooth expansion identifies leading contributions to the Gaussian stiffnesses without fixing all microscopic matching coefficients.

The charging approximation $\varepsilon(N)\simeq UN(N-1)/2$ reproduces the onsite energies for $N=0,1,2$. At unit filling $N_i=1+\delta N_i$, so the number-linear term vanishes at fixed total number and the smooth quadratic contribution is
\begin{equation}
    H_{\rm loc}^{\rm LP}
    \longrightarrow
    \frac{Ua}{2\pi^2}
    \int dx\,(\partial_x\phi)^2
    +\ldots ,
    \label{eq:Hloc_cont}
\end{equation}
where
\begin{equation}
    \delta N_i^{\rm sm}
    \equiv (N_i-1)_{\rm sm}
    \simeq
    -\frac{a}{\pi}\partial_x\phi(x_i).
\end{equation}
The quadratic charging approximation gives $B_{\rm loc}^{(2)}=Ua/\pi$; the exact compressibility requires the full interacting model. The full JC spectrum renormalizes $B_{\rm loc}$ and generates higher, irrelevant powers of $\partial_x\phi$ (Supplemental Material, Sec.~S3.B).

For the noncanonical single-polariton transfer, define
\begin{align}
    \mathcal A_i
    &\equiv P_-a_iP_-,
    \\
    \mathcal S_i
    &\equiv -P_-\sigma_i^-P_-.
\end{align}
Both lower $N_{\rm tot}$ by one, so their leading smooth
forms are
\begin{equation}
    \mathcal A(x)\sim\alpha_0e^{i\theta(x)},
    \qquad
    \mathcal S(x)\sim\beta_0e^{i\theta(x)}.
    \label{eq:charge_one_smooth}
\end{equation}
For the uniform-phase liquid, $\alpha_0\beta_0>0$ and Eq.~\eqref{eq:Hhop_LP} gives
\begin{equation}
    H_{\rm hop}^{\rm LP}
    \sim
    -2g_l\alpha_0\beta_0
    \sum_i\cos(\theta_{i+1}-\theta_i).
\end{equation}
Using $\theta_{i+1}-\theta_i=a\partial_x\theta+\ldots$ and $\sum_i\rightarrow a^{-1}\int dx$ yields
\begin{equation}
    H_{\rm hop}^{\rm LP}
    \longrightarrow
    \frac{A_{\rm hop}}{2\pi}
    \int dx\,(\partial_x\theta)^2+\ldots ,
    \label{eq:Hhop_cont}
\end{equation}
with
\begin{equation}
    A_{\rm hop}
    =
    2\pi g_la\alpha_0\beta_0>0.
    \label{eq:A_hop}
\end{equation}
The density dependence of the amplitudes also contributes to $B_{\rm hop}$ (Supplemental Material, Sec.~S3.C).

The projected QRM density operator has the smooth
expansion
\begin{equation}
    \Qop_i
    =
    \overline{\Qop}
    +
    Z_Q\delta N_i^{\rm sm}
    +\ldots ,
    \label{eq:Q_smooth}
\end{equation}
where $Z_Q$ is the overlap with the conserved density, including the vacuum-projector contribution. The product of the linear smooth components yields $VZ_Q^2\sum_i\delta N_i^{\rm sm}\delta N_{i+1}^{\rm sm}$ and hence
\begin{equation}
    H_{Q,{\rm fs}}^{\rm LP}
    =
    \frac{\delta B_{Q,{\rm fs}}}{2\pi}
    \int dx\,(\partial_x\phi)^2+\ldots ,
    \label{eq:HQ_cont}
\end{equation}
where
\begin{equation}
    \delta B_{Q,{\rm fs}}
    =
    \frac{2VaZ_Q^2}{\pi}>0
    \label{eq:BQ_positive}
\end{equation}
for $V>0$ and nonzero $Z_Q$. Other smooth and harmonic contributions renormalize the full density stiffness with signs not fixed by Eq.~\eqref{eq:BQ_positive} (Supplemental Material, Sec.~S3.D).

The resonant pair process involves the directly
projected charge-two operator
\begin{equation}
    \mathcal P_i
    \equiv P_-a_i^2P_-
    =
    \sum_{n\geq2}q_nX_i^{n-2,n}.
    \label{eq:P_pair_operator}
\end{equation}
Since
\begin{equation}
    [N_i,\mathcal P_i]=-2\mathcal P_i,
\end{equation}
its leading smooth form is
\begin{equation}
    \mathcal P(x)\sim C_0e^{2i\theta(x)}.
    \label{eq:pair_smooth}
\end{equation}
Since $\mathcal P_i\ne\mathcal A_i^2$, $C_0$ must be matched independently.

The pair Hamiltonian becomes
\begin{equation}
    H_{\rm pair}^{\rm LP}
    \sim
    2V|C_0|^2
    \sum_i
    \cos\!\left[2(\theta_{i+1}-\theta_i)\right].
    \label{eq:pair_cosine_bond}
\end{equation}
Around the uniform single-polariton background,
\begin{equation}
    \cos[2a\partial_x\theta]
    =
    1-2a^2(\partial_x\theta)^2+\ldots ,
\end{equation}
and hence
\begin{equation}
    H_{\rm pair}^{\rm LP}
    \longrightarrow
    \frac{\delta A_{\rm pair}^{(0)}}{2\pi}
    \int dx\,(\partial_x\theta)^2+\ldots ,
    \label{eq:Hpair_cont}
\end{equation}
with
\begin{equation}
    \delta A_{\rm pair}^{(0)}
    =
    -8\pi Va|C_0|^2<0
    \label{eq:Apair_negative}
\end{equation}
for nonzero $C_0$. Positive pair transfer thus softens the leading phase stiffness about this background. Density-dependent amplitudes and higher harmonics provide further renormalizations (Supplemental Material, Sec.~S3.E).

Collecting the smooth terms gives
\begin{equation}
    H_G
    =
    \frac1{2\pi}\int dx
    \left[
        A(\partial_x\theta)^2
        +
        B(\partial_x\phi)^2
    \right],
    \label{eq:H_gaussian_AB}
\end{equation}
where schematically
\begin{align}
    A
    &=
    A_{\rm hop}
    +\delta A_{\rm pair}^{(0)}
    +\ldots ,
    \label{eq:A_total}\\
    B
    &=
    B_{\rm loc}
    +B_{\rm hop}
    +\delta B_Q
    +\delta B_{\rm pair}
    +\ldots .
    \label{eq:B_total}
\end{align}
Here $\delta B_Q$ includes $\delta B_{Q,{\rm fs}}$ and other density-channel corrections; the ellipses denote further short-distance renormalizations. Stability requires $A,B>0$, with both coefficients having dimensions of energy times length.

Introducing
\begin{equation}
    u=\sqrt{AB},
    \qquad
    K=\sqrt{\frac AB},
    \label{eq:uK_AB}
\end{equation}
we obtain
\begin{equation}
    H_{\rm TLL}
    =
    \frac{u}{2\pi}\int dx
    \left[
        K(\partial_x\theta)^2
        +
        K^{-1}(\partial_x\phi)^2
    \right].
    \label{eq:TLL_hamiltonian}
\end{equation}
Thus $A=uK$ and $B=u/K$.

The two identified smooth QRM contributions obey
\begin{equation}
    \delta B_{Q,{\rm fs}}>0,
    \qquad
    \delta A_{\rm pair}^{(0)}<0.
    \label{eq:QRM_stiffness_signs}
\end{equation}
Their effect follows from
\begin{equation}
    \frac{\delta K}{K}
    =
    \frac12
    \left(
        \frac{\delta A}{A}
        -
        \frac{\delta B}{B}
    \right).
\end{equation}
At fixed matching amplitudes, both contributions favor decreasing $K$ (Supplemental Material, Sec.~S3.G); the complete $V$ dependence is tested numerically in Sec.~\ref{sec:bkt_ed}.

The expansion presumes a stable uniform-phase background. Its fixed-amplitude bond energy is $-J_1\cos\delta+J_2\cos(2\delta)$, with $J_1=2g_l\alpha_0\beta_0$ and $J_2=2V|C_0|^2$, and positive curvature at $\delta=0$ requires $J_1>4J_2$. The criterion applies only to local stability of the uniform-phase configuration (Supplemental Material, Sec.~S3.F).

\subsection{Commensurability and sine-Gordon theory}
\label{subsec:commensurate_SG}

Harmonics of the projected operators carry momenta $2\pi r\rho_0$ and are nonoscillatory when $r\rho_0a$ is integer. At unit filling,
\begin{equation}
    \rho_0a=1,
    \label{eq:unit_filling}
\end{equation}
and
\begin{equation}
    e^{2i\pi\rho_0x_i}
    =
    e^{2\pi i\,i}
    =
    1.
\end{equation}
The leading allowed harmonic is $r=1$, giving
\begin{equation}
    H_u
    =
    g_u\int dx\,\cos(2\phi).
    \label{eq:umklapp}
\end{equation}

The coefficient $g_u$ is nonuniversal (Supplemental Material, Sec.~S3.H). The perturbation is already allowed at $V=0$; the QRM modifies its amplitude and the stiffnesses governing its relevance.

The low-energy Hamiltonian is
\begin{equation}
    \begin{split}
        H_{\rm SG}
        ={}&
        \frac{u}{2\pi}\int dx
        \left[
            K(\partial_x\theta)^2
            +
            K^{-1}(\partial_x\phi)^2
        \right]
        \\
        &+
        g_u\int dx\,\cos(2\phi)
        +\ldots .
    \end{split}
    \label{eq:sine_gordon}
\end{equation}
A local $\cos(2\theta)$ perturbation is forbidden by the global $U(1)$ symmetry,
\begin{equation}
    \theta(x)\rightarrow\theta(x)+\alpha.
\end{equation}
A local charge-two vertex changes excitation number, whereas pair transfer depends on a neutral phase difference.

Integrating out the conjugate momentum of $\phi$ gives
the Gaussian Euclidean action
$S_0=(2\pi K)^{-1}\int d\tau dx\,
[u^{-1}(\partial_\tau\phi)^2+u(\partial_x\phi)^2]$.
Its vertex correlations imply the scaling dimension
\begin{equation}
    \Delta_\alpha
    =
    \frac{\alpha^2K}{4},
\end{equation}
and consequently
\begin{equation}
    \Delta_{\cos(2\phi)}=K.
    \label{eq:cos2phi_dimension}
\end{equation}
The derivation is given in Supplemental Material, Sec.~S3.H.

Near the Gaussian fixed line, the leading umklapp is
irrelevant for $K>2$, marginal for $K=2$, and relevant
for $K<2$. The critical infrared value approached from
the gapless side is
\begin{equation}
    K_{\rm BKT}=2.
    \label{eq:K_BKT}
\end{equation}
For a dimensionless umklapp coupling $y$ with a
conventional normalization, the leading flows are
\begin{align}
    \frac{dK}{dl}
    &=
    -\frac12K^2y^2+\ldots ,
    \label{eq:RG_K}\\
    \frac{dy}{dl}
    &=
    (2-K)y+\ldots .
    \label{eq:RG_y}
\end{align}
The normalization of $y$ fixes the numerical coefficient in the first flow equation. The critical separatrix approaches $(K,y)=(2,0)$ at long distances, so the bare Gaussian ratio $\sqrt{A/B}=2$ does not determine a microscopic critical coupling. Higher harmonics have dimensions $r^2K$ and are irrelevant at this fixed point.

Within the assumed single-mode regime, the identified stiffness contributions favor
\begin{equation}
    \left.\delta K\right|_{
        \substack{\text{identified smooth terms}\\
                  \text{fixed matching amplitudes}}
    }<0,
    \label{eq:QRM_K_down}
\end{equation}
and hence the approach to the existing commensurate BKT instability.

In the insulating phase, umklapp pins $\phi$. Since $\delta N_{\rm tot}=-[\phi(\mathcal L)-\phi(0)]/\pi$ for $\mathcal L=La$, a soliton between adjacent minima ($|\Delta\phi|=\pi$) carries one unit of charge. Its finite energy produces the charge gap (Supplemental Material, Sec.~S3.H).

For dimensionless lattice momentum $q=ka$ and structure factor normalized per cell,
\begin{equation}
    S(q)
    =
    \frac{K}{2\pi}|q|
    +o(|q|),
    \label{eq:Sq_lowq}
\end{equation}
and hence
\begin{equation}
    K
    =
    2\pi\lim_{q\rightarrow0}
    \frac{S(q)}{|q|}.
\end{equation}
This normalization follows from the conserved polariton density; using $\Qop_i$ would not in general yield the same normalization (Supplemental Material, Sec.~S3.I).

For a periodic chain of $L$ cells,
$q_{\min}=2\pi/L$, and we define
\begin{equation}
    K_S(L)
    =
    2\pi\frac{S(q_{\min})}{q_{\min}}
    =
    LS(2\pi/L).
    \label{eq:KS_finite}
\end{equation}
The estimator approaches the infrared $K$ in the gapless thermodynamic limit. At finite $L$, $K_S(L)=2$ is a pseudocritical criterion subject to slow logarithmic corrections.

\section{Strong-coupling analysis of the charge gap}
\label{sec:strong_coupling}

Complementing the continuum theory, we expand about the unit-filled Mott state to examine the competition between transport channels. Separating the density and pair coefficients gives
\begin{equation}
 W=g_lT+V_d D+V_pR,
 \label{eq:sc_W}
\end{equation}
where $T=H_l/g_l$, $D=4\sum_i n_i^c n_{i+1}^c$, and $R=\sum_i(a_i^{\dagger 2}a_{i+1}^{2}+\hc)$. The QRM has $V_d=V_p=V$, while the density-only control has $V_p=0$. We use both projected and microscopic operators, expanding about isolated JC cells for $g_l>0$ and $g_l,|V_d|,|V_p|\ll U$.

The lowest unperturbed states in the sectors $N=L,L\pm1$ are the Mott state and single-doublon or single-hole states. The first-order density shifts are $LV_d$, $(L+4)V_d$, and $(L-2)V_d$, respectively. Doublon and hole hopping amplitudes are $g_l(1+\sqrt2)/4$ and $g_l/2$, with band minima at zero momentum; pair transfer has no first-order matrix elements. Thus
\begin{equation}
 \Delta_c^{(1)}=U-\frac{3+\sqrt2}{2}g_l+2V_d.
 \label{eq:sc_first}
\end{equation}

Let $|\psi_j\rangle$ be the normalized zero-momentum state in the lowest unperturbed subspace $P_j$ of sector $N=L+j$ ($j=0,\pm1$), with energy $E_j^{(0)}$. The second-order correction is
\begin{equation}
 E_j^{(2)}=-\sum_{\mu\notin P_j}
 \frac{|\langle\mu|W|\psi_j\rangle|^2}{E_\mu^{(0)}-E_j^{(0)}}.
 \label{eq:sc_second}
\end{equation}
Translation symmetry fixes these eigenstates along weak-coupling rays with positive first-order hopping. The sum includes both JC branches in the microscopic model and only lower polaritons in the projected model.

The neighboring doublon configurations $|2,1\rangle$ and $|1,2\rangle$ in the zero-momentum state can reach a common triply occupied configuration $|3,0\rangle$ by single and pair transfer. The single-transfer amplitude is $-g_l t_1 k_3$ or $-g_l t_3 k_1$, depending on bond orientation, and the competing pair amplitude is $V_pq_2q_3$. With
\begin{align}
 a_h&=t_2k_1=\frac{2+\sqrt2}{4},\quad
 b_h=t_1k_2=\frac{1}{2\sqrt2},\nonumber\\
 d_h&=t_3k_1=\frac{\sqrt3+\sqrt2}{2\sqrt2},\quad
 p_h=q_2q_3=\frac{\sqrt6+\sqrt2}{2},
 \label{eq:sc_amplitudes}
\end{align}
and $D_3=\varepsilon_3-\varepsilon_2=g_r(1+\sqrt2-\sqrt3)$, the contribution from the intermediate triply occupied configurations is
\begin{equation}
 -\frac{(d_hg_l-p_hV_p)^2+(b_hg_l-p_hV_p)^2}{D_3}.
 \label{eq:sc_interference}
\end{equation}
The positive mixed term reduces the virtual energy gain in the particle sector, reflecting the same competing signs as in Eq.~\eqref{eq:pair_cosine_bond}.

Combining the second-order energies in the three number sectors yields, for rings with $L\geq6$,
\begin{widetext}
\begin{equation}
 \Delta_c^{\rm LP}=U-\frac{3+\sqrt2}{2}g_l+2V_d
 +\frac{4(a_h^2+b_h^2-a_hb_h)}{U}g_l^2
 -\frac{(d_hg_l-p_hV_p)^2+(b_hg_l-p_hV_p)^2}{D_3}
 +O(\lambda^3/g_r^2),
 \label{eq:sc_gap_lp}
\end{equation}
\begin{align}
 \Delta_c^{\rm micro}={}&U-\frac{3+\sqrt2}{2}g_l+2V_d
 +\frac{1}{g_r}\bigg[
 \left(3-\frac{9\sqrt2}{8}\right)g_l^2
 +\frac{3\sqrt2}{2}g_l V_d
 +(4+3\sqrt2)g_l V_p\nonumber\\
 &\hspace{5em}-(3+2\sqrt2)V_d^2
 -(4+5\sqrt2)V_p^2\bigg]
 +O(\lambda^3/g_r^2),
 \label{eq:sc_gap_micro}
\end{align}
\end{widetext}
where $\lambda=\max(g_l,|V_d|,|V_p|)$. The projected density operator is diagonal, while microscopic photon density connects opposite JC branches and generates the additional $g_lV_d$ and $V_d^2$ terms.

The mixed coefficient of $g_lV_p/g_r$ is $8.302861$ in the projected model and $4+3\sqrt2\simeq8.242641$ microscopically (a $0.73\%$ difference). The pure pair term lowers the gap; the net pair correction is positive for $g_l/V_p>1.343$ in the microscopic model and $>1.318$ in the projected model, for $V_p>0$. These inequalities determine the sign of the second-order pair contribution within the perturbative regime.

Six-cell ED along $V_d=V_p=0.4g_l$ verifies both expansions: at $g_l/U=0.04$ the gap errors are $4.38\times10^{-5}$ and $1.08\times10^{-4}$ in units of $U$ for the projected and microscopic models, decreasing to $6.59\times10^{-6}$ and $1.45\times10^{-5}$ at $g_l/U=0.02$. Full derivations and convergence checks are given in Supplemental Material, Sec.~S7. The expansion accounts for the interference mechanism in the strong-coupling Mott regime, away from the BKT transition.

\section{Results and discussion}
\label{sec:bkt_ed}

We use periodic chains at unit filling and energies in units of $U$. To test the continuum mechanism, we first consider the full photon--qubit Hamiltonian and then use the projected model to access larger rings and explore pseudocritical tunability. The Exact Diagonalization (ED) basis, matrix elements, convergence checks and additional observables are documented in Supplemental Material, Secs.~S4 and S5.

For a periodic chain we evaluate the structure factor
\begin{equation}
    S(q)
    =
    \frac1L\langle D_qD_{-q}\rangle,
    \qquad
    D_q=\sum_j e^{iqj}(N_j-1),
\end{equation}
where $N_j$ is the local excitation number, $a_j^\dagger a_j+\sigma_j^+\sigma_j^-$ in the microscopic model, and use Eq.~\eqref{eq:KS_finite}~\cite{HaldaneLuttinger1981,Cazalilla2004,GiamarchiBook2003}. The canonical charge gap is~\cite{KuhnerWhiteMonien2000,XueMCJC2017}
\begin{equation}
    \Delta_c(L)
    =
    E_0(N+1)+E_0(N-1)-2E_0(N),
    \qquad N=L.
    \label{eq:charge_gap}
\end{equation}
Here charge denotes the conserved excitation number. A uniform twist $\Phi$ attaches phases $e^{i\Phi/L}$ to single transfer and $e^{2i\Phi/L}$ to pair transfer in one direction, leaving local JC exchange unchanged. We extract the stiffness from
\begin{equation}
    E_0(\Phi)-E_0(0)
    =
    \frac{\rho_s}{2L}\Phi^2+O(\Phi^4).
\end{equation}
We combine $\rho_s$ with $\kappa_L\simeq1/(L\Delta_c)$ to obtain~\cite{HaldaneLuttinger1981,Cazalilla2004,GiamarchiBook2003}
\begin{equation}
    K_{\rm hydro}
    =
    \pi\sqrt{\rho_s\kappa_L}.
\end{equation}
\subsection{Microscopic response to the quarton interaction}
\label{sec:microscopic_validation}

With the cell spacing set to one, the phase and density response coefficients are
\begin{align}
 A_L&=\pi L\left.\frac{\partial^2 E_0(\Phi)}{\partial\Phi^2}\right|_{\Phi=0},\nonumber\\
 B_L&=\frac{L\Delta_c(L)}{\pi}.
 \label{eq:micro_response}
\end{align}
We diagonalize Eq.~\eqref{eq:H_micro} with both JC branches and all photon occupations allowed at fixed total number. At $g_l/U=1.2$, increasing $V/U$ from zero to $0.06$ reduces $A_L/U$ by $21.6\%$, $27.2\%$, and $32.9\%$ and increases $B_L/U$ by $45.7\%$, $54.9\%$, and $64.7\%$ for $L=4,6,8$, respectively. Both response trends are monotonic at the sampled interaction strengths for every size (Supplemental Material, Table~S8). For $L=8$, $A_L/U$ decreases from $1.4164$ to $0.9500$, $B_L/U$ increases from $0.4500$ to $0.7411$, and $K_S$ decreases from $1.9937$ to $1.4755$. With density repulsion alone the endpoint values are $1.2514$, $0.6247$, and $1.7134$, respectively. For all three sizes, restoring resonant pair exchange at $V/U=0.06$ further reduces $A_L$ and $K_S$ and increases $B_L$ relative to the density-only control. These trends support the signs of the leading continuum contributions in Eqs.~\eqref{eq:BQ_positive} and \eqref{eq:Apair_negative}, without separately determining the nonuniversal amplitudes $Z_Q$ and $C_0$. Both coefficients describe finite-size responses, with $B_L$ lacking a thermodynamic TLL stiffness interpretation in the insulating regime. The microscopic comparisons and extended size-dependent response data are given in Supplemental Material, Fig.~S3 and Sec.~S8.E; additional projection diagnostics appear in Fig.~S2 and Sec.~S8.D.

The absolute values of $K_S$ differ between the projected and microscopic models, although their interaction-induced reductions are similar. In particular, after separately tuning the bare hopping of each model to $K_S(0)=2.05$ and holding it fixed, the $L=8$ reductions at $V/U=0.06$ are $0.5470$ and $0.5075$, respectively, differing by $7.2\%$ relative to the projected reduction (Supplemental Material, Table~S7). The agreement supports the projected description of the nonlinear response, while the absolute critical couplings remain sensitive to the projection.

The suppression of $K_S$ persists even at the symmetric MCJC point $g_l=g_r$, corresponding to $g_l/U=1+1/\sqrt{2}$. Between $V/U=0$ and $0.06$, the microscopic $K_S$ decreases from $2.2271$ to $2.0037$ for $L=4$, from $2.2101$ to $1.8325$ for $L=6$, and from $2.1529$ to $1.6900$ for $L=8$. For each of the sampled interaction strengths $V/U=0,0.01,0.02,0.04,0.06$, the symmetric point gives the largest sampled $K_S$ on the interval $0.4\leq g_l/U\leq g_r/U$. Thus at $V/U=0.06$, none of these sampled hoppings yields $K_S\geq2$ for $L=6,8$. This suggests a substantial narrowing of the finite-size region with $K_S>2$, possibly preceding the disappearance of the liquid window at stronger QRM coupling. However, the sampled maximum need not be the global maximum, and the finite-size criterion alone does not establish the closure of a thermodynamic gapless phase. The symmetric-point data and extended hopping scan are given in Supplemental Material, Table~S10 and Sec.~S8.G.

At $g_l/U=1.2$, the microscopic $L=8$ estimator is already below two at $V=0$. At $g_l/U=1.4$, the microscopic $K_S=2$ pseudocrossings occur at $V/U=0.032815$, $0.016965$, and $0.008166$ for $L=4,6,8$, respectively (Supplemental Material, Sec.~S8.D). The pronounced drift toward smaller $V/U$ suggests that the interaction scale for suppressing the liquid may be considerably smaller than the projected estimates; these sizes cannot distinguish a small finite thermodynamic threshold from a vanishing one. The projected boundary displacement is therefore not independently validated quantitatively. The candidate twisted-boundary level-spectroscopy criterion gives no bracketed microscopic crossing in the sizes and parameter range investigated, including at $V=0$. Its asymptotic BKT multiplet assignment remains unverified for this model. Further comparisons and virtual-branch corrections are given in Supplemental Material, Secs.~S8.A--S8.D, and the spectral tests in Sec.~S8.F.

\subsection{Projected finite-size localization diagnostics}

\begin{figure*}[t]
    \centering
    \includegraphics[width=0.98\textwidth]{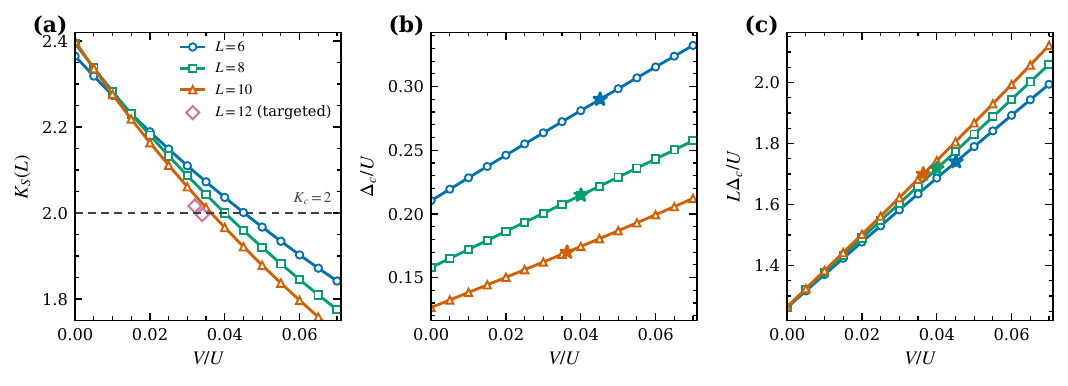}
    \caption{
    Finite-size BKT diagnostics for the full
    resonant-QRM projected model at fixed $g_l/U=1.2$.
    (a) Structure-factor estimator
    $K_S(L)=LS(2\pi/L)$ for $L=6,8,10$, together with
    targeted $L=12$ points near the universal threshold
    $K=2$. Increasing $V/U$ drives $K_S$ through the finite-size pseudocrossing at two.
    (b) Canonical charge gap $\Delta_c/U$.
    (c) Rescaled charge gap $L\Delta_c/U$.
    Near each size's $K_S=2$ crossing the weak size
    dependence of $L\Delta_c$ is consistent with the
    $1/L$ charge scale expected in the critical
    finite-size regime. The crossings provide finite-size pseudocritical
    diagnostics only.
    }
    \label{fig:bkt_diagnostics}
\end{figure*}

The reduced Hamiltonian permits larger rings. We take $n_{\max}=5$ unless stated otherwise; increasing it to six changes $K_S$ by less than approximately $3.5\times10^{-6}$ in the projected pseudocritical window. At $g_l/U=1.2$ the projected bare system has $K_S>2$ on the sizes considered. Figure~\ref{fig:bkt_diagnostics}(a) shows a monotonic reduction of $K_S$ through two, with $V/U=0.045185$, $0.040043$, $0.036372$, and $0.033615$ at the pseudocrossings for $L=6,8,10,12$. Their drift is subject to the slow corrections characteristic of BKT criticality~\cite{Kosterlitz1974,KashurnikovSvistunov1996,GiamarchiBook2003}.

Figures~\ref{fig:bkt_diagnostics}(b) and \ref{fig:bkt_diagnostics}(c) show the canonical charge gap and $L\Delta_c$. At the corresponding crossings, $\Delta_c/U$ decreases from $0.290044$ to $0.169964$ between $L=6$ and $10$, while $L\Delta_c/U$ changes from $1.74027$ to $1.69964$, consistent with a finite-size $1/L$ charge scale~\cite{HaldaneLuttinger1981,GiamarchiBook2003}. The projected hydrodynamic estimator follows the downward trend of $K_S$ (Supplemental Material, Sec.~S5.D). These signatures are consistent with the commensurate BKT scenario but do not establish thermodynamic BKT scaling.

\subsection{Quarton control of the BKT pseudocritical boundary}
\label{sec:bkt_boundary}

To quantify the nonlinear tunability within the projected model, we scan $g_l/U$ at fixed $V/U$ and determine
\begin{equation}
K_S[(g_l/U)_c,V/U,L]=2.
\end{equation}
We use $V/U=0,0.01,\ldots,0.06$ and $L=6,8,10,12$.

\begin{figure*}[t]
\centering
\includegraphics[width=0.98\textwidth]{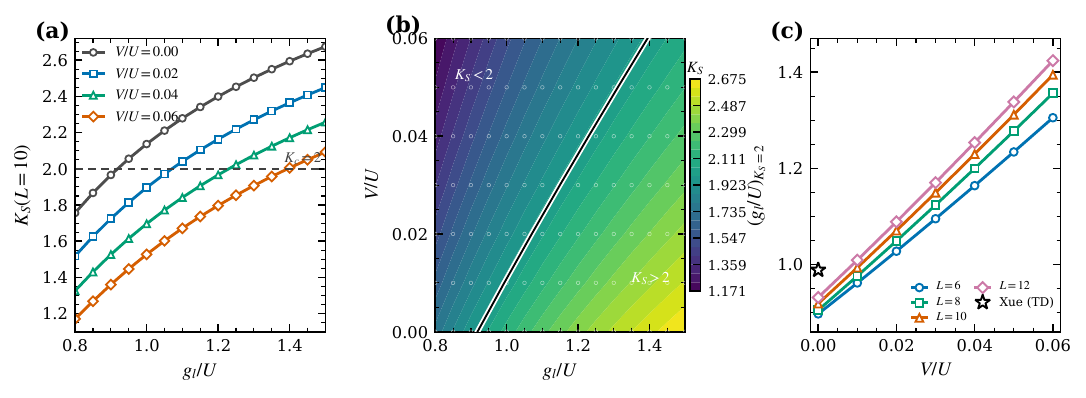}
\caption{Quarton control of the finite-size pseudocritical boundary in the lower-polariton projected model.  (a) Representative $L=10$ structure-factor estimates $K_S(g_l/U)$ at fixed $V/U=0$, $0.02$, $0.04$, and $0.06$; the dashed line marks $K=2$.  (b) Two-dimensional $L=10$ landscape of $K_S$ in the $(g_l/U,V/U)$ plane.  The solid contour denotes $K_S=2$ and separates the finite-size regions with $K_S>2$ and $K_S<2$; the plotted landscape uses explicitly evaluated grid points and does not extrapolate into an unsampled region.  (c) Extracted $K_S=2$ pseudocritical boundary for $L=6,8,10,12$.  The star marks the thermodynamic $V=0$ MCJC benchmark obtained from Ref.~\cite{XueMCJC2017}.  The monotonic displacement with $V/U$ shows strong nonlinear tunability; we keep the size dependence visible and do not interpret it as a thermodynamic critical curve.}
\label{fig:tunable_boundary}
\end{figure*}

Figure~\ref{fig:tunable_boundary} shows representative $L=10$ cuts, the finite-size $K_S$ landscape and the extracted pseudocritical curves. Increasing $V/U$ shifts the crossings systematically toward larger $g_l/U$.

For $L=12$, the crossing moves from $0.931321$ at $V=0$ to $1.423843$ at $V/U=0.06$, a displacement of about $52.9\%$ within the projected model. The corresponding displacements for $L=6,8,10$ are $45.5\%$, $49.9\%$, and $51.8\%$. The largest-ring endpoint corresponds to $g_l/g_r\simeq0.834$, where the local projection is not perturbatively controlled by a small coupling ratio. The quantitative scope of these percentages is limited to the projected Hamiltonian.

The literature thermodynamic MCJC estimate at $V=0$, $(g_l/g_r)_c\simeq0.579$~\cite{XueMCJC2017}, corresponds to $(g_l/U)_c\simeq0.988$. The projected $K_S=2$ crossings for $L=4,6,8,10,12$ are $0.9437$, $0.8970$, $0.9048$, $0.9184$, and $0.9313$, respectively; the microscopic crossings for $L=4,6,8$ are $1.1043$, $1.1239$, and $1.2113$. The microscopic crossings move away from the literature value over these sizes, and neither sequence establishes convergence to it. A candidate twisted-boundary diagnostic in the projected model also shifts systematically with $V$, but yields different absolute couplings (Supplemental Material, Sec.~S8.F). The QRM provides an independent control axis for the approach to the commensurate instability; no thermodynamic boundary is inferred. The projected structure-factor boundary data are tabulated in Supplemental Material, Sec.~S6.A.

\subsection{Density repulsion versus resonant pair exchange}
\label{sec:model_decomposition}

To separate the two QRM channels, we compare three nested projected Hamiltonians:
\begin{align}
H_{\rm bare}&=H_{\rm loc}^{\rm LP}+H_{\rm hop}^{\rm LP},\\
H_{\rm dens}&=H_{\rm bare}+H_Q^{\rm LP},\\
H_{\rm full}&=H_{\rm bare}+H_Q^{\rm LP}+H_{\rm pair}^{\rm LP}.
\end{align}
The density-only model is a numerical control; the equal-frequency QRM retains pair exchange.

\begin{figure*}[t]
\centering
\includegraphics[width=0.98\textwidth]{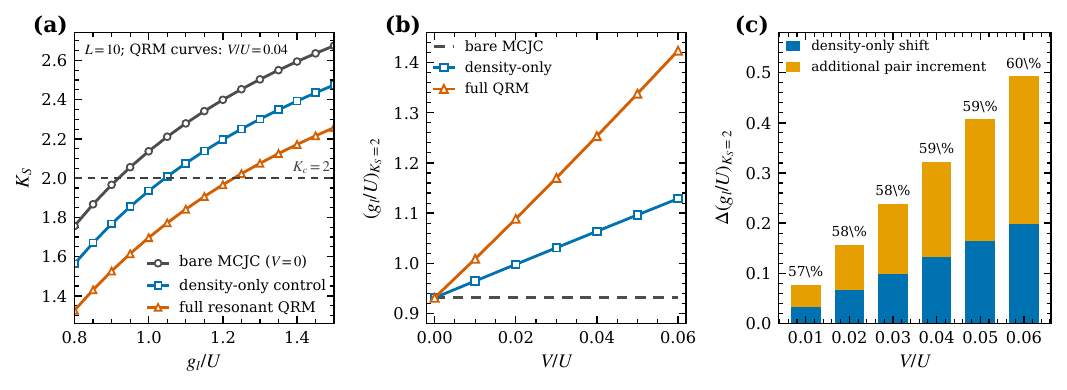}
\caption{Decomposition of the QRM-induced boundary shift within the lower-polariton projected model.  (a) Representative $L=10$ curves comparing the bare MCJC, density-only control, and full resonant-QRM models at $V/U=0.04$.  The horizontal dashed line marks $K=2$.  (b) Finite-size $K_S=2$ boundaries as a function of $V/U$ for $L=12$.  Density repulsion alone shifts the boundary, while the complete resonant QRM produces a substantially larger displacement.  (c) Boundary displacement for $L=12$ relative to the bare MCJC, separated into the density-only shift and the additional increment obtained when pair exchange is restored.  The percentage labels give the fraction of the total pseudocritical displacement obtained by restoring pair exchange in the density-only model.}
\label{fig:qrm_decomposition}
\end{figure*}

Figures~\ref{fig:qrm_decomposition}(a) and \ref{fig:qrm_decomposition}(b) show that density repulsion shifts the pseudocritical hopping, while restoring pair exchange produces a substantially larger displacement across the scanned range.

At $L=12$ and $V/U=0.06$, the bare, density-only and full-QRM crossings are $0.931321$, $1.128831$, and $1.423843$. The total displacement relative to the bare MCJC crossing is $1.423843-0.931321=0.492522$. Density repulsion alone accounts for $1.128831-0.931321=0.197510$; restoring pair hopping at the same density coupling gives a further displacement of $1.423843-1.128831=0.295012$. Thus pair exchange accounts for $0.295012/0.492522\simeq59.9\%$ of the total displacement in this nested-model comparison at fixed $L$ and $V/U$.

The increments are obtained from differences between the pseudocritical couplings of nested projected models and therefore have no interpretation as additive perturbative energy corrections. The larger shift with pair exchange is consistent with the stiffness mechanism and the transport interference discussed in Secs.~\ref{sec:low_energy} and \ref{sec:strong_coupling}. The full comparison is given in Supplemental Material, Sec.~S6.B. Additional staggered-density diagnostics are reported in Sec.~S5.F; they do not establish the absence of competing phases in the thermodynamic limit.

\subsection{Experimental feasibility}
\label{sec:experimental}

For representative local couplings $g_r/2\pi\sim25$--$40~\mathrm{MHz}$, the charging scale is $U/2\pi\sim15$--$25~\mathrm{MHz}$ and $g_l/2\pi\sim18$--$30~\mathrm{MHz}$ at $g_l/U=1.2$. The projected pseudocritical window $V/U\sim0.03$--$0.05$ corresponds to $V/2\pi\sim0.45$--$1.25~\mathrm{MHz}$, or $\chi_Q/2\pi\sim1.8$--$5~\mathrm{MHz}$. These scales are modest compared with quarton nonlinearities~\cite{YeQuarton2021}.

Neighboring resonators must remain sufficiently close to resonance to retain pair transfer, whose detuning phase is $e^{2i(\omega_i-\omega_{i+1})t}$. Detuning can suppress this channel but also modifies the JC resonance conditions and would require recalibration for a density-only comparison. The local self-Kerr terms must be compensated or included in the calibrated spectrum, and the additional QRM mode must be spectrally separated by the circuit design (Supplemental Material, Secs.~S1.B and S1.C). The pure quartic potential alone does not guarantee this separation. Quantitative device predictions require the microscopic model or virtual-branch corrections. Density correlations and particle-addition/removal spectroscopy give access to $K_S$ and $\Delta_c$, respectively. Loss and decoherence rates must remain small compared with relevant many-body scales, including the finite-chain level spacing near criticality.

\section{Conclusions}
\label{sec:conclusions}

In conclusion, we have predicted a route to realizing BKT quantum criticality in a superconducting circuit-QED platform using QRMs. The QRM provides an independent nonlinear control of the approach to the commensurate BKT instability in an MCJC polariton lattice. At resonance, repulsive cross-Kerr coupling and coherent two-photon exchange persist in the projected lower-polariton regime. The continuum theory identifies positive forward-scattering density and negative smooth phase-stiffness contributions, favoring a reduction of $K$ toward the universal infrared threshold $K=2$ within the single-component regime. Independently, the strong-coupling expansion reveals destructive interference between single-polariton and pair-transfer processes, which can enhance the insulating charge gap even when virtual upper polaritons are included.

Full photon--qubit exact diagonalization (ED) numerics support the suppression of the phase response and the enhancement of the density response for $L=4,6,8$. Even at the symmetric MCJC point, the QRM substantially reduces $K_S$; at $V/U=0.06$ the estimator falls below two throughout the sampled $g_l\leq g_r$ interval for $L=6,8$. The projected model further exhibits a systematic displacement of the finite-size pseudocritical boundary, with resonant pair exchange contributing significantly. The absolute pseudocritical couplings depend on the projection, and the available microscopic diagnostics establish neither the closure of the thermodynamic liquid window nor a thermodynamic BKT boundary. A thermodynamic boundary could be investigated using density-matrix renormalization group (DMRG) calculations.

These findings connect engineered nonlinear circuit interactions to the collective physics of commensurate polariton localization and suggest a route to controlling quantum BKT physics in superconducting lattices.

\section{Acknowledgements}
N.S. is grateful to University Grants Commission (UGC), Government of India, for support.
\bibliographystyle{apsrev4-2}
\bibliography{mcjc_qrm_references}

\end{document}


\title{Supplemental Material for\\
``Berezinskii--Kosterlitz--Thouless quantum criticality in a superconducting circuit-QED architecture''}

\author{Nabaneet Sharma}
\affiliation{School of Physical Sciences, Indian Association for the Cultivation of Science, Kolkata 700032, India}

\author{Bimalendu Deb}
\affiliation{Centre for Quantum Engineering, Research and Education (CQuERE), TCG CREST, Salt Lake, Kolkata 700091, India}

\date{\today}
\maketitle

We give the circuit and polariton derivations, continuum matching, numerical methods and finite-size diagnostics, followed by the strong-coupling expansion and microscopic tests of the projection. All calculations refer to the ideal compensated resonant Hamiltonian of the main text.

\section{Quarton and QRM derivation}
\label{supp:qrm}

\subsection{From the Josephson potential to a positive quartic element}
\label{supp:single_quarton}

For a conventional Josephson junction,
\begin{equation}
    U_J(\varphi)
    =
    -E_J\cos\varphi
    =
    -E_J
    +\frac{E_J}{2}\varphi^2
    -\frac{E_J}{24}\varphi^4
    +O(\varphi^6).
    \label{supp:eq:JJ_expand}
\end{equation}
A flux-biased quarton consists of $n$ identical junctions in series and a parallel junction of energy $\alpha E_J$ biased by half a flux quantum~\cite{Ye2021}:
\begin{align}
    U(\varphi)
    &=
    -nE_J\cos\!\left(\frac{\varphi}{n}\right)
    -\alpha E_J\cos(\varphi-\pi)
    \nonumber\\
    &=
    -nE_J\cos\!\left(\frac{\varphi}{n}\right)
    +\alpha E_J\cos\varphi .
    \label{supp:eq:general_quarton}
\end{align}
The quarton point occurs at
\begin{equation}
    \alpha=\frac{1}{n}.
    \label{supp:eq:alpha_quarton}
\end{equation}
At this value,
\begin{equation}
    U_Q(\varphi)
    =
    -nE_J\cos\!\left(\frac{\varphi}{n}\right)
    +\frac{E_J}{n}\cos\varphi .
    \label{supp:eq:UQ_exact}
\end{equation}
Expanding both cosines gives
\begin{align}
    -nE_J\cos\!\left(\frac{\varphi}{n}\right)
    &=-nE_J
      +\frac{E_J}{2n}\varphi^2
      -\frac{E_J}{24n^3}\varphi^4
      +\frac{E_J}{720n^5}\varphi^6
      +O(\varphi^8),
      \label{supp:eq:branch1_expand}
      \\
    \frac{E_J}{n}\cos\varphi
    &=\frac{E_J}{n}
      -\frac{E_J}{2n}\varphi^2
      +\frac{E_J}{24n}\varphi^4
      -\frac{E_J}{720n}\varphi^6
      +O(\varphi^8).
      \label{supp:eq:branch2_expand}
\end{align}
The quadratic terms cancel exactly.  Defining
\begin{equation}
    E_Q
    \equiv
    E_J\left(\frac{1}{n}-\frac{1}{n^3}\right)
    >0,
    \label{supp:eq:EQ_def}
\end{equation}
we obtain, up to an irrelevant constant,
\begin{equation}
    U_Q(\varphi)
    =
    \frac{E_Q}{24}\varphi^4
    -\frac{E_Q}{720}
    \frac{n^2+1}{n^2}\varphi^6
    +O(\varphi^8).
    \label{supp:eq:quarton_expand}
\end{equation}
The quadratic inductive energy vanishes and the leading quartic energy is positive.

\subsection{Quartic potential of the quarton-ring modulator}
\label{supp:qrm_ring}

The QRM consists of four quarton branches arranged around a ring.  Denote
the four node phases by $\varphi_1,\ldots,\varphi_4$.  Retaining the leading
quarton nonlinearity from Eq.~\eqref{supp:eq:quarton_expand}, the ring
potential is
\begin{equation}
    U_{\rm QRM}
    =
    \frac{E_Q}{24}
    \left[
    (\varphi_1-\varphi_2)^4
    +(\varphi_2-\varphi_3)^4
    +(\varphi_3-\varphi_4)^4
    +(\varphi_4-\varphi_1)^4
    \right].
    \label{supp:eq:QRM_nodes}
\end{equation}
Following the normal-mode decomposition of the QRM \cite{Ye2021}, define
\begin{align}
    \varphi_a&=\varphi_1-\varphi_3,
    \nonumber\\
    \varphi_b&=\varphi_2-\varphi_4,
    \nonumber\\
    \varphi_c&=\varphi_1-\varphi_2+\varphi_3-\varphi_4.
    \label{supp:eq:QRM_modes}
\end{align}
The common mode drops out of all branch differences.  The four phase
differences can be written, up to overall signs that are irrelevant for a
fourth power, as
\begin{align}
    \varphi_1-\varphi_2
    &=\frac{1}{2}(\varphi_a-\varphi_b+\varphi_c),
    \nonumber\\
    \varphi_2-\varphi_3
    &=\frac{1}{2}(\varphi_a+\varphi_b-\varphi_c),
    \nonumber\\
    \varphi_3-\varphi_4
    &=\frac{1}{2}(-\varphi_a+\varphi_b+\varphi_c),
    \nonumber\\
    \varphi_4-\varphi_1
    &=-\frac{1}{2}(\varphi_a+\varphi_b+\varphi_c).
    \label{supp:eq:branch_modes}
\end{align}
Substituting Eq.~\eqref{supp:eq:branch_modes} into
Eq.~\eqref{supp:eq:QRM_nodes} gives
\begin{align}
    U_{\rm QRM}
    =\frac{E_Q}{384}
    \Big[&
    (\varphi_a-\varphi_b+\varphi_c)^4
    +(\varphi_a+\varphi_b-\varphi_c)^4
    \nonumber\\
    &+(-\varphi_a+\varphi_b+\varphi_c)^4
    +(\varphi_a+\varphi_b+\varphi_c)^4
    \Big].
    \label{supp:eq:QRM_before_expand}
\end{align}
Ring symmetry cancels all monomials odd in any normal coordinate, leaving
\begin{equation}
    U_{\rm QRM}
    =
    \frac{E_Q}{96}
    \left[
        \varphi_a^4+\varphi_b^4+\varphi_c^4
        +6\left(
            \varphi_a^2\varphi_b^2
            +\varphi_a^2\varphi_c^2
            +\varphi_b^2\varphi_c^2
        \right)
    \right].
    \label{supp:eq:QRM_normal_modes}
\end{equation}
To retain only modes $a,b$, we assume that the circuit provides a separated $c$ mode. The pure quartic potential alone does not establish this separation; the linear circuit and any required shunts must be designed accordingly. Projecting $c$ onto its ground sector shifts the quadratic frequencies at leading order and gives
\begin{equation}
    U_{ab}^{(4)}
    =
    \frac{E_Q}{96}
    \left(
        \varphi_a^4+\varphi_b^4
        +6\varphi_a^2\varphi_b^2
    \right).
    \label{supp:eq:QRM_two_mode}
\end{equation}

\subsection{Quantization and number-conserving quartic processes}
\label{supp:qrm_quantization}

Quantize the two low-frequency modes according to
\begin{equation}
    \varphi_\mu
    =
    \lambda_\mu
    \left(c_\mu+c_\mu^\dagger\right),
    \qquad
    \mu=a,b,
    \label{supp:eq:phase_quantization}
\end{equation}
where $\lambda_\mu\equiv\varphi_{{\rm zpf},\mu}$ is the zero-point phase
fluctuation.  For a transmon-like mode one may write
\begin{equation}
    \lambda_\mu
    =
    \left(\frac{2E_{C,\mu}}{E_{J,\mu}^{\rm eff}}\right)^{1/4},
    \label{supp:eq:zpf}
\end{equation}
with the understanding that the effective linear mode parameters are those
of the calibrated circuit.

The cross-quartic part of Eq.~\eqref{supp:eq:QRM_two_mode} is
\begin{equation}
    H_\times
    =
    \frac{E_Q}{16}
    \lambda_a^2\lambda_b^2
    (c_a+c_a^\dagger)^2
    (c_b+c_b^\dagger)^2.
    \label{supp:eq:cross_quartic_quantized}
\end{equation}
Using
\begin{equation}
    (c+c^\dagger)^2
    =
    c^2+c^{\dagger2}+2n+1,
    \qquad n=c^\dagger c,
    \label{supp:eq:square_identity}
\end{equation}
the part conserving the total excitation number is
\begin{align}
    \left[(c_a+c_a^\dagger)^2(c_b+c_b^\dagger)^2\right]_{\Delta N=0}
    ={}&(2n_a+1)(2n_b+1)
    \nonumber\\
    &+c_a^{\dagger2}c_b^2
    +c_a^2c_b^{\dagger2}.
    \label{supp:eq:cross_nc}
\end{align}
Defining the cross-Kerr coefficient
\begin{equation}
    \chi_Q
    \equiv
    \frac{E_Q}{4}\lambda_a^2\lambda_b^2,
    \label{supp:eq:chi_def}
\end{equation}
we obtain
\begin{align}
    H_\times^{(\Delta N=0)}
    ={}&
    \chi_Q n_an_b
    +\frac{\chi_Q}{4}
    \left(
        c_a^{\dagger2}c_b^2
        +c_a^2c_b^{\dagger2}
    \right)
    \nonumber\\
    &+\frac{\chi_Q}{2}(n_a+n_b)
    +\frac{\chi_Q}{4}.
    \label{supp:eq:cross_final_before_shift}
\end{align}
The last two terms are absorbed into the calibrated frequencies and energy origin.

The same QRM potential also generates local positive quartic corrections.
The number-conserving part of a single-mode quartic operator is
\begin{equation}
    \left[(c+c^\dagger)^4\right]_{\Delta N=0}
    =
    6n(n-1)+12n+3.
    \label{supp:eq:self_quartic_identity}
\end{equation}
Consequently the $\varphi_\mu^4$ term in
Eq.~\eqref{supp:eq:QRM_two_mode} contributes
\begin{equation}
    \frac{\delta U_\mu}{2}n_\mu(n_\mu-1)
    +\delta\omega_\mu n_\mu
    +\mathrm{const.},
    \qquad
    \delta U_\mu=\delta\omega_\mu
    =\frac{E_Q}{8}\lambda_\mu^4.
    \label{supp:eq:self_kerr_shift}
\end{equation}
The local Kerr correction must be compensated or included in the onsite spectrum; the frequency shift is absorbed into the calibrated resonance. Define
\begin{equation}
    V\equiv\frac{\chi_Q}{4}>0.
    \label{supp:eq:V_def}
\end{equation}

Following Ref.~\cite{Ye2021}, identical local negative-Kerr compensators can cancel the positive Kerr terms in Eq.~\eqref{supp:eq:self_kerr_shift}. Each resonator participates in two QRM bonds:
\begin{equation}
U_{\mathrm{self}}^{(4)}
=\frac{E_Q}{48}\sum_i\phi_i^4.
\end{equation}
Consider identical local Josephson compensators
with potentials
\begin{equation}
U_{\mathrm{comp},i}=-E_{J,c}\cos\phi_i.
\end{equation}
Their quartic contributions cancel the QRM-induced
local terms when
\begin{equation}
E_{J,c}=\frac{E_Q}{2}.
\end{equation}
This condition assumes matched mode participation; generally the quartic coefficients are matched after linear-mode diagonalization. The compensators' quadratic contributions are absorbed into the calibrated parameters, with $\omega_q=\omega_c$.
Within this ideal quartic-order compensation scheme,
the local self-Kerr terms vanish, while the
intersite interaction remains
\begin{equation}
U_{\mathrm{int}}^{(4)}
=\frac{E_Q}{16}\sum_i\phi_i^2\phi_{i+1}^2.
\end{equation}
Neglecting residual higher-order terms and parasitics, the resonant bond is
\begin{equation}
    H_{ab}^{\rm QRM}
    =
    4V n_an_b
    +V\left(
        c_a^{\dagger2}c_b^2
        +c_a^2c_b^{\dagger2}
    \right).
    \label{supp:eq:QRM_bond}
\end{equation}
For transmon-like zero-point fluctuations,
Eq.~\eqref{supp:eq:chi_def} may equivalently be written
\begin{equation}
    \chi_Q
    =
    \frac{E_Q}{2}
    \sqrt{
        \frac{E_{C,a}E_{C,b}}
             {E_{J,a}^{\rm eff}E_{J,b}^{\rm eff}}
    }.
    \label{supp:eq:chi_circuit}
\end{equation}

\subsection{Why pair exchange is resonant at equal mode frequencies}
\label{supp:qrm_resonance}

Let the uncoupled mode Hamiltonian be
\begin{equation}
    H_0^{ab}
    =
    \omega_a n_a+\omega_b n_b.
\end{equation}
In the corresponding interaction picture,
\begin{equation}
    c_a^{\dagger2}c_b^2
    \longrightarrow
    e^{2i(\omega_a-\omega_b)t}
    c_a^{\dagger2}c_b^2.
    \label{supp:eq:pair_interaction_picture}
\end{equation}
Thus the cross-Kerr term $n_an_b$ is always stationary, while pair exchange
is stationary when
\begin{equation}
    \omega_a=\omega_b.
    \label{supp:eq:resonance_condition}
\end{equation}
Terms changing total excitation number are discarded in the rotating-wave approximation. Pair exchange is off-resonant when $2|\omega_a-\omega_b|$ greatly exceeds the relevant pair-transfer matrix elements, although detuning also changes the JC resonance conditions.

\section{Lower-polariton projection of the resonant MCJC--QRM model}
\label{supp:projection}

\subsection{Single-cell Jaynes--Cummings eigenstates}
\label{supp:JC_eigenstates}

We define the JC cells using the strong local coupling $g_r$, following
the MCJC construction of Ref.~\cite{Xue2017}.  At resonance,
$\omega_q=\omega_c\equiv\omega$, the Hamiltonian of cell $i$ is
\begin{equation}
    H_{{\rm JC},i}
    =
    \omega a_i^\dagger a_i
    +\omega\sigma_i^+\sigma_i^-
    +g_r\left(
        a_i^\dagger\sigma_i^-
        +a_i\sigma_i^+
    \right).
    \label{supp:eq:JC_local}
\end{equation}
The local excitation operator
\begin{equation}
    \hat{\mathcal N}_i
    =
    a_i^\dagger a_i+\sigma_i^+\sigma_i^-
    \label{supp:eq:local_excitation}
\end{equation}
commutes with $H_{{\rm JC},i}$.  In the $n\ge1$ excitation manifold, the
basis $\{\ket{n,g},\ket{n-1,e}\}$ gives
\begin{equation}
    H_{{\rm JC},i}^{(n)}
    =
    n\omega\,\mathbf{1}
    +g_r\sqrt n
    \begin{pmatrix}
    0&1\\
    1&0
    \end{pmatrix}.
    \label{supp:eq:JC_matrix}
\end{equation}
Diagonalization gives
\begin{equation}
    \ket{n,\pm}
    =
    \frac{\ket{n,g}\pm\ket{n-1,e}}{\sqrt2},
    \qquad
    E_{n,\pm}
    =
    n\omega\pm g_r\sqrt n.
    \label{supp:eq:JC_polaritons}
\end{equation}
The vacuum is $\ket{0,g}$ with zero excitation energy in the convention used
here.

Retain the vacuum and lower branch:
\begin{equation}
    \ket{0}\equiv\ket{0,g},
    \qquad
    \ket{n}\equiv\ket{n,-}\quad(n\ge1),
    \label{supp:eq:LP_notation}
\end{equation}
with local projector
\begin{equation}
    P_{-,i}
    =
    \ket{0}\bra{0}
    +\sum_{n\ge1}\ket{n,-}\bra{n,-}.
    \label{supp:eq:local_projector}
\end{equation}
The many-body projector is
\begin{equation}
    P_-=\prod_iP_{-,i}.
    \label{supp:eq:global_projector}
\end{equation}
Introduce Hubbard operators
\begin{equation}
    X_i^{nm}=\ket{n}_i\bra{m},
    \qquad
    N_i=\sum_{n\ge0}nX_i^{nn}.
    \label{supp:eq:Hubbard_def}
\end{equation}

The literal projected local Hamiltonian is
\begin{equation}
    P_-H_{{\rm JC},i}P_-
    =
    \omega N_i-g_r\sqrt{N_i}.
    \label{supp:eq:JC_projected_raw}
\end{equation}
Subtracting the conserved reference energy $(\omega-g_r)N_{\rm tot}$ gives
\begin{equation}
    \varepsilon_n
    =
    g_r(n-\sqrt n),
    \qquad
    H_{\rm loc}^{\rm LP}
    =
    g_r\sum_i\left(N_i-\sqrt{N_i}\right).
    \label{supp:eq:Hloc_final}
\end{equation}
In particular,
\begin{equation}
    \varepsilon_0=\varepsilon_1=0,
    \qquad
    \varepsilon_2=(2-\sqrt2)g_r.
\end{equation}
The natural two-polariton charging scale is therefore the discrete curvature
\begin{equation}
    U
    \equiv
    \varepsilon_2+\varepsilon_0-2\varepsilon_1
    =
    (2-\sqrt2)g_r,
    \label{supp:eq:U_def}
\end{equation}
so that
\begin{equation}
    \frac{g_r}{U}
    =
    \frac{1}{2-\sqrt2}
    =
    1+\frac{1}{\sqrt2}.
    \label{supp:eq:gr_over_U}
\end{equation}
The exact onsite spectrum is retained; $U$ is an energy unit.

\subsection{Projected charge-one operators and weak MCJC hopping}
\label{supp:charge_one_projection}

For $n\ge2$,
\begin{align}
    a\ket{n,-}
    &=
    \frac{1}{\sqrt2}
    \left[
        \sqrt n\ket{n-1,g}
        -\sqrt{n-1}\ket{n-2,e}
    \right],
    \label{supp:eq:a_on_LP}
\end{align}
Therefore
\begin{equation}
    \bra{n-1,-}a\ket{n,-}
    =
    \frac{\sqrt n+\sqrt{n-1}}{2},
    \qquad n\ge2.
    \label{supp:eq:t_n_ge2}
\end{equation}
For the first excitation the vacuum overlap is $1/\sqrt2$; hence
\begin{equation}
    t_1=\frac{1}{\sqrt2},
    \qquad
    t_{n\ge2}
    =
    \frac{\sqrt n+\sqrt{n-1}}{2}.
    \label{supp:eq:t_n_final}
\end{equation}
Hence
\begin{equation}
    P_-a_iP_-
    =
    \sum_{n\ge1}t_nX_i^{n-1,n}.
    \label{supp:eq:a_projected}
\end{equation}

The qubit lowering operator acts as
\begin{equation}
    \sigma^-\ket{n,-}
    =
    -\frac{1}{\sqrt2}\ket{n-1,g}.
    \label{supp:eq:sigma_on_LP}
\end{equation}
The overlaps are $-1/2$ for $n\geq2$ and $-1/\sqrt2$ for $n=1$:
\begin{equation}
    P_-\sigma_i^-P_-
    =
    -\sum_{n\ge1}k_nX_i^{n-1,n},
    \qquad
    k_1=\frac1{\sqrt2},
    \qquad
    k_{n\ge2}=\frac12.
    \label{supp:eq:sigma_projected}
\end{equation}

The weak MCJC link is oriented as
\begin{equation}
    H_l
    =
    g_l\sum_i
    \left(
        \sigma_{i+1}^+a_i
        +a_i^\dagger\sigma_{i+1}^-
    \right),
    \label{supp:eq:weak_link_micro}
\end{equation}
Using Eqs.~\eqref{supp:eq:a_projected} and \eqref{supp:eq:sigma_projected},
\begin{align}
    P_-\sigma_{i+1}^+a_iP_-
    =
    -\sum_{\substack{m\ge1\\n\ge0}}
    t_mk_{n+1}
    X_i^{m-1,m}X_{i+1}^{n+1,n}.
    \label{supp:eq:weak_link_projected_oneway}
\end{align}
Therefore
\begin{equation}
    H_{\rm hop}^{\rm LP}
    =
    -g_l\sum_i
    \sum_{\substack{m\ge1\\n\ge0}}
    t_mk_{n+1}
    \left(
        X_i^{m-1,m}X_{i+1}^{n+1,n}
        +\hc
    \right).
    \label{supp:eq:Hhop_final}
\end{equation}
Representative oriented-bond matrix elements are
\begin{align}
    \bra{0,1}H_{\rm hop}^{\rm LP}\ket{1,0}
    &=-\frac{g_l}{2},
    \label{supp:eq:hop_10_01}
    \\
    \bra{1,1}H_{\rm hop}^{\rm LP}\ket{2,0}
    &=-\frac{2+\sqrt2}{4}g_l,
    \label{supp:eq:hop_20_11}
    \\
    \bra{0,2}H_{\rm hop}^{\rm LP}\ket{1,1}
    &=-\frac{g_l}{2\sqrt2},
    \label{supp:eq:hop_11_02}
    \\
    \bra{1,2}H_{\rm hop}^{\rm LP}\ket{2,1}
    &=-\frac{1+\sqrt2}{4}g_l.
    \label{supp:eq:hop_21_12}
\end{align}
The entries in each ket are the occupations of consecutive cells.

\subsection{Projected photon density and the dressed QRM density operator}
\label{supp:density_projection}

For $n\ge1$,
\begin{align}
    \bra{n,-}a^\dagger a\ket{n,-}
    &=
    \frac12\left[n+(n-1)\right]
    =n-\frac12.
    \label{supp:eq:photon_number_expectation}
\end{align}
The vacuum has zero photon number.  Consequently
\begin{align}
    P_-a_i^\dagger a_iP_-
    &=
    \sum_{n\ge1}
    \left(n-\frac12\right)X_i^{nn}
    \nonumber\\
    &=
    N_i-\frac12+\frac12P_{0,i},
    \qquad P_{0,i}=X_i^{00}.
    \label{supp:eq:photon_number_projected}
\end{align}
It is therefore useful to introduce
\begin{equation}
    \Qop_i
    \equiv
    2N_i-1+P_{0,i},
    \label{supp:eq:Q_def}
\end{equation}
for which
\begin{equation}
    P_-a_i^\dagger a_iP_-=\frac{\Qop_i}{2}.
    \label{supp:eq:nc_Q}
\end{equation}
The local eigenvalues are
\begin{equation}
    \Qop(0)=0,
    \qquad
    \Qop(n)=2n-1\quad(n\ge1).
    \label{supp:eq:Q_eigenvalues}
\end{equation}
Projecting the microscopic QRM density interaction
$4Vn_i^cn_{i+1}^c$ therefore gives
\begin{equation}
    H_Q^{\rm LP}
    =
    V\sum_i\Qop_i\Qop_{i+1}.
    \label{supp:eq:HQ_final}
\end{equation}
The vacuum projector distinguishes this interaction from $VN_iN_{i+1}$.

\subsection{Direct projection of the resonant pair operator}
\label{supp:pair_projection}

The pair-transfer term must be projected as the composite operator $a^2$.
Define
\begin{equation}
    q_n
    \equiv
    \bra{n-2}a^2\ket{n,-}.
    \label{supp:eq:q_def}
\end{equation}
Here the final state at $n=2$ is the vacuum; $a^2\ket{2,-}=\ket{0,g}$. Thus
\begin{equation}
    q_2=1.
    \label{supp:eq:q2}
\end{equation}
For $n\ge3$,
\begin{equation}
    a^2\ket{n,-}
    =
    \frac{1}{\sqrt2}
    \left[
        \sqrt{n(n-1)}\ket{n-2,g}
        -\sqrt{(n-1)(n-2)}\ket{n-3,e}
    \right].
    \label{supp:eq:a2_on_LP}
\end{equation}
Taking the lower-branch overlap gives
\begin{equation}
    q_{n\ge3}
    =
    \frac{
        \sqrt{n(n-1)}
        +\sqrt{(n-1)(n-2)}
    }{2}.
    \label{supp:eq:q_n_final}
\end{equation}
Hence
\begin{equation}
    P_-a_i^2P_-
    =
    \sum_{n\ge2}q_nX_i^{n-2,n}.
    \label{supp:eq:a2_projected}
\end{equation}

It is important that direct projection of $a^2$ is not equal to two
successive applications of the projected single-photon operator.  Let
$Q_-=1-P_-$.  Inserting the resolution of identity between the two photon
operators gives
\begin{align}
    P_-a^2P_-
    &=
    P_-a(P_-+Q_-)aP_-
    \nonumber\\
    &=
    (P_-aP_-)^2
    +P_-aQ_-aP_-.
    \label{supp:eq:direct_vs_sequential}
\end{align}
Sequential projection omits the second term; for the lowest pair process,
\begin{equation}
    q_2=1,
    \qquad
    t_2t_1
    =
    \frac{2+\sqrt2}{4}
    \simeq0.8536.
    \label{supp:eq:q2_vs_t}
\end{equation}
Thus
\begin{equation}
    P_-a^2P_-\neq(P_-aP_-)^2.
    \label{supp:eq:direct_projection_neq}
\end{equation}

The projected resonant pair-transfer Hamiltonian is consequently
\begin{equation}
    H_{\rm pair}^{\rm LP}
    =
    V\sum_i
    \sum_{\substack{m\ge2\\n\ge0}}
    q_mq_{n+2}
    \left(
        X_i^{m-2,m}X_{i+1}^{n+2,n}
        +\hc
    \right).
    \label{supp:eq:Hpair_final}
\end{equation}
As a direct check,
\begin{equation}
    \bra{0,2}H_{\rm pair}^{\rm LP}\ket{2,0}
    =Vq_2^2
    =V.
    \label{supp:eq:pair_20_02}
\end{equation}

\subsection{Complete projected Hamiltonian, symmetries, and accuracy of the projection}
\label{supp:full_projected_model}

Collecting Eqs.~\eqref{supp:eq:Hloc_final},
\eqref{supp:eq:Hhop_final}, \eqref{supp:eq:HQ_final}, and
\eqref{supp:eq:Hpair_final} gives the projected resonant-QRM MCJC model
\begin{equation}
    H_{\rm LP}
    =
    H_{\rm loc}^{\rm LP}
    +H_{\rm hop}^{\rm LP}
    +H_Q^{\rm LP}
    +H_{\rm pair}^{\rm LP}.
    \label{supp:eq:HLP_complete}
\end{equation}
Each transport process conserves total occupation:
\begin{equation}
    [H_{\rm LP},N_{\rm tot}]=0,
    \qquad
    N_{\rm tot}=\sum_iN_i.
    \label{supp:eq:number_conservation}
\end{equation}
Translation by one JC cell is also a symmetry.

Up to the conserved number-linear reference energy, Eq.~\eqref{supp:eq:HLP_complete} is exact as the projected operator $P_-H_{\rm micro}P_-$, but it is not an all-orders elimination of the upper polariton branch.  If $Q_-=1-P_-$ and $W$ denotes the intercell couplings,
the energy-dependent effective Hamiltonian has the schematic form
\begin{equation}
    H_{\rm eff}(E)
    =
    P_-H P_-
    +P_-HQ_-
    \frac{1}{E-Q_-HQ_-}
    Q_-HP_- .
    \label{supp:eq:SW_caveat}
\end{equation}
The resolvent term accounts for virtual upper-branch processes; Sec.~\ref{sec:supp_micro} gives the perturbative construction and numerical assessment. The local splitting is $\Delta_n^{\rm LP-UP}=2g_r\sqrt n$, which is not a uniform many-body gap.
\section{Detailed continuum derivation of the projected model}
\label{sec:supp_continuum}

The projected Hamiltonian of Eq.~\eqref{supp:eq:HLP_complete} is the starting point for the single-component continuum theory of the ordinary MCJC liquid.

We take
\begin{equation}
    x_i=ia,\qquad
    \mathcal L=La,\qquad
    \bar n=\rho_0a,
\end{equation}
where $a$ is the JC-cell spacing, $L$ is the number of cells,
and $\mathcal L$ is the physical length. We set $\hbar=1$.
The commensurate case considered in this work has $\bar n=1$.

Microscopic matching coefficients are nonuniversal and are not determined by evaluating JC matrix elements at the mean occupation.

\subsection{Bosonization conventions and operator content}
\label{subsec:supp_bosonization_conventions}

We assume one hydrodynamic mode associated with conserved polariton number. Other phases are not excluded by the microscopic symmetries.

Introduce conjugate fields satisfying
\begin{equation}
    [\phi(x),\partial_y\theta(y)]
    =i\pi\delta(x-y).
    \label{eq:S3_commutator}
\end{equation}
The smooth density is
\begin{equation}
    \rho_{\rm sm}(x)
    =\rho_0-\frac{1}{\pi}\partial_x\phi(x).
\end{equation}
In the harmonic-fluid description~\cite{Haldane1981,Giamarchi2003}, the density expansion is
\begin{equation}
    \rho(x)
    =
    \rho_0-\frac{1}{\pi}\partial_x\phi(x)
    +\sum_{p\geq1}
    A_p\cos\!\left[
        2p\bigl(\pi\rho_0x-\phi(x)\bigr)
    \right]+\ldots .
    \label{eq:S3_density_expansion}
\end{equation}
Define
\begin{equation}
    \Xi(x)=\pi\rho_0x-\phi(x).
    \label{eq:S3_Xi}
\end{equation}

The harmonic structure follows from the particle-label
field
\begin{equation}
    \ell(x)=\rho_0x-\frac{\phi(x)}{\pi}.
\end{equation}
For a monotonic particle-label field with $\ell(x_j)=j$, Poisson summation gives
\begin{align}
    \rho(x)
    &=
    \partial_x\ell(x)
    \sum_{j\in\mathbb Z}\delta\!\left(\ell(x)-j\right)
    \nonumber\\
    &=
    \left(\rho_0-\frac{\partial_x\phi}{\pi}\right)
    \sum_{p\in\mathbb Z}e^{2ip\Xi(x)},
\end{align}
Combining opposite harmonics gives Eq.~\eqref{eq:S3_density_expansion} after matching.

For a lattice cell, $N_i\simeq a\rho(x_i)$ at leading
long wavelength. Denoting only its smooth fluctuation by
$\delta n_i^{\rm sm}$, we have
\begin{equation}
    (N_i-\bar n)_{\rm sm}
    \equiv\delta n_i^{\rm sm}
    \simeq-\frac{a}{\pi}\partial_x\phi(x_i).
    \label{eq:S3_delta_n}
\end{equation}
Oscillatory density components are treated separately.

The phase convention follows from
Eq.~\eqref{eq:S3_commutator}. Up to zero-mode conventions,
\begin{equation}
    [\phi(x),\theta(y)]
    =\frac{i\pi}{2}\operatorname{sgn}(y-x),
\end{equation}
and therefore
\begin{equation}
    [\rho_{\rm sm}(x),\theta(y)]
    =i\delta(x-y).
\end{equation}
Including the number zero mode gives
\begin{equation}
    [N_{\rm tot},e^{iq\theta(x)}]
    =-q\,e^{iq\theta(x)}.
\end{equation}
Consequently, an operator satisfying
\begin{equation}
    [N_{\rm tot},\mathcal O_q]=-q\mathcal O_q
    \label{eq:S3_charge_q}
\end{equation}
has the expansion
\begin{equation}
    \mathcal O_q(x)
    =
    e^{iq\theta(x)}
    \sum_{p\in\mathbb Z}
    C_p^{(q)}e^{2ip\Xi(x)}
    +\ldots .
    \label{eq:S3_generic_charge_operator}
\end{equation}
Thus annihilation operators carry $e^{+iq\theta}$ with the
commutator and density conventions used here.

Matching includes short-distance ordering effects; the amplitudes are not condensate expectation values.

A Hermitian neutral operator has the general expansion
\begin{align}
    \mathcal O_0(x)
    ={}&
    \overline{\mathcal O}_0
    +Z_{\mathcal O}\delta n^{\rm sm}(x)
    +Y_{\mathcal O}:[\delta n^{\rm sm}(x)]^2:
    +\ldots
    \nonumber\\
    &+
    \sum_{p\geq1}
    \left[
        D_{\mathcal O,p}e^{2ip\Xi(x)}
        +D_{\mathcal O,p}^{*}e^{-2ip\Xi(x)}
    \right]
    +\ldots .
    \label{eq:S3_neutral_operator}
\end{align}
A constant shift of $\phi$ makes the total leading commensurate vertex real.

\subsection{Local Jaynes--Cummings spectrum}
\label{subsec:S3_local}

After subtraction of the number-linear reference energy,
the exact onsite spectrum is
\begin{equation}
    \varepsilon_n=g_r(n-\sqrt n),
    \qquad \varepsilon_0=\varepsilon_1=0,
    \label{eq:S3_epsilon}
\end{equation}
and
\begin{equation}
    H_{\rm loc}^{\rm LP}
    =\sum_i\varepsilon(N_i).
    \label{eq:S3_Hloc}
\end{equation}

Because $N_i$ has nonnegative integer eigenvalues, the
spectrum can be expressed through falling factorials,
\begin{equation}
    N^{\underline r}=N(N-1)\cdots(N-r+1),
\end{equation}
as
\begin{equation}
    \varepsilon(N)
    =
    \sum_{r\geq2}\frac{U_r}{r!}N^{\underline r},
    \label{eq:S3_Newton}
\end{equation}
with
\begin{equation}
    U_r
    =
    \sum_{m=0}^{r}
    (-1)^{r-m}{r\choose m}\varepsilon_m.
    \label{eq:S3_Ur}
\end{equation}
For each integer occupation $N=n$, the series terminates
at $r=n$. In particular,
\begin{equation}
    U_2
    =
    \varepsilon_2-2\varepsilon_1+\varepsilon_0
    =(2-\sqrt2)g_r\equiv U,
    \label{eq:S3_U2}
\end{equation}
whereas
\begin{equation}
    U_3
    =\varepsilon_3-3\varepsilon_2
    =g_r(3\sqrt2-\sqrt3-3).
\end{equation}
Higher coefficients encode the nonquadratic JC spectrum.
To identify the lowest charging contribution, temporarily
restrict the local occupations to $n=0,1,2$. In that
subspace,
\begin{equation}
    \varepsilon(N)=\frac U2N(N-1)
    \label{eq:S3_low_occ_onsite}
\end{equation}
At unit filling, $N_i=1+\delta n_i$ gives $N_i(N_i-1)=\delta n_i+(\delta n_i)^2$. The linear term vanishes at fixed number, so
\begin{equation}
    H_{\rm loc}^{(2)}
    =\frac U2\sum_i(\delta n_i)^2.
    \label{eq:S3_Hloc_quadratic}
\end{equation}
Keeping the smooth density component and using
$\sum_i\rightarrow a^{-1}\int dx$ gives
\begin{align}
    H_{\rm loc}^{(2)}
    &\simeq
    \frac{U}{2a}\int dx\,
    \frac{a^2}{\pi^2}(\partial_x\phi)^2
    \nonumber\\
    &=\frac{Ua}{2\pi^2}\int dx\,(\partial_x\phi)^2.
    \label{eq:S3_Hloc_cont}
\end{align}

Higher onsite terms renormalize the quadratic coefficient and generate irrelevant powers of the density gradient:
\begin{equation}
    H_{\rm loc,sm}^{\rm LP}
    =
    \frac{B_{\rm loc}}{2\pi}
    \int dx\,(\partial_x\phi)^2
    +H_{\rm loc}^{\rm irr}.
    \label{eq:S3_Bloc}
\end{equation}
The lowest charging estimate is
\begin{equation}
    B_{\rm loc}^{(2)}=\frac{Ua}{\pi}.
    \label{eq:S3_Bloc_low}
\end{equation}
This estimate is not the exact compressibility; oscillatory matching also contributes to commensurate vertices.

\subsection{Occupation-dependent single-polariton transfer}
\label{subsec:S3_hopping}

Define
\begin{align}
    \mathcal A_i
    &\equiv P_-a_iP_-
    =\sum_{n\geq1}t_nX_i^{n-1,n},
    \label{eq:S3_A_def}\\
    \mathcal S_i
    &\equiv-P_-\sigma_i^-P_-
    =\sum_{n\geq1}k_nX_i^{n-1,n}.
    \label{eq:S3_S_def}
\end{align}
Since $[N_i,X_i^{nm}]=(n-m)X_i^{nm}$, both operators lower the local charge by one.
The projected weak link is
\begin{equation}
    H_{\rm hop}^{\rm LP}
    =
    -g_l\sum_i
    \left(
        \mathcal A_i\mathcal S_{i+1}^{\dagger}
        +\mathcal A_i^\dagger\mathcal S_{i+1}
    \right).
    \label{eq:S3_Hhop_compact}
\end{equation}

For clarity, an auxiliary canonical lowering operator
\begin{equation}
    b_i=\sum_{n\geq1}\sqrt n\,X_i^{n-1,n}
\end{equation}
allows the exact representations
\begin{equation}
    \mathcal A_i=b_if_A(N_i),\qquad
    \mathcal S_i=b_if_S(N_i),
\end{equation}
where
\begin{equation}
    f_A(n)=\frac{t_n}{\sqrt n},\qquad
    f_S(n)=\frac{k_n}{\sqrt n}.
\end{equation}

Their continuum expansions are
\begin{align}
    \mathcal A(x)
    &=
    e^{i\theta(x)}
    \sum_{p\in\mathbb Z}
    A_p^{(a)}e^{2ip\Xi(x)}+\ldots ,
    \label{eq:S3_A_bos}\\
    \mathcal S(x)
    &=
    e^{i\theta(x)}
    \sum_{p\in\mathbb Z}
    A_p^{(s)}e^{2ip\Xi(x)}+\ldots .
    \label{eq:S3_S_bos}
\end{align}
The JC matrix elements enter the nonuniversal amplitudes.

Keeping the smooth components, write
\begin{equation}
    \mathcal A_i\simeq\alpha(\nu_i)e^{i\theta_i},
    \qquad
    \mathcal S_i\simeq\beta(\nu_i)e^{i\theta_i},
    \label{eq:S3_hopping_smooth_ops}
\end{equation}
where $\nu_i=\bar n+\delta n_i^{\rm sm}$.
In the ordinary real, uniform-phase liquid, the leading
amplitudes can be taken real with $\alpha_0\beta_0>0$.
Then
\begin{equation}
    H_{\rm hop}^{\rm sm}
    \simeq
    -2g_l\sum_i
    \alpha(\nu_i)\beta(\nu_{i+1})
    \cos(\theta_{i+1}-\theta_i).
    \label{eq:S3_Hhop_smooth}
\end{equation}

The smooth amplitude expansion at $\bar n=1$ is
\begin{align}
    \alpha(\nu)
    &=\alpha_0+\alpha_1\delta n
      +\frac12\alpha_2(\delta n)^2+\ldots ,\\
    \beta(\nu)
    &=\beta_0+\beta_1\delta n
      +\frac12\beta_2(\delta n)^2+\ldots .
\end{align}
The derivatives parameterize continuum matching, not a unique interpolation of JC matrix elements. At leading derivative order,
\begin{equation}
    \alpha(\nu_i)\beta(\nu_{i+1})
    \simeq h_0+h_1\delta n_i^{\rm sm}
       +h_2(\delta n_i^{\rm sm})^2+\ldots ,
\end{equation}
where
\begin{align}
    h_0&=\alpha_0\beta_0,\\
    h_1&=\alpha_1\beta_0+\alpha_0\beta_1,\\
    h_2&=\frac12\alpha_2\beta_0+\alpha_1\beta_1
        +\frac12\alpha_0\beta_2.
    \label{eq:S3_h2}
\end{align}

For gradient expansions we use the bond midpoint
$x_{i+1/2}=(i+1/2)a$. Taylor expansion gives
\begin{equation}
    \Delta\theta_i
    \equiv\theta_{i+1}-\theta_i
    =
    a\partial_x\theta
    +\frac{a^3}{24}\partial_x^3\theta+\ldots ,
\end{equation}
with derivatives evaluated at $x_{i+1/2}$. Therefore
\begin{equation}
    \cos\Delta\theta_i
    =
    1-\frac{a^2}{2}(\partial_x\theta)^2
    +\text{higher-gradient terms}.
\end{equation}
The quadratic phase energy is
\begin{equation}
    H_{\rm hop,\theta}
    =
    g_lh_0\sum_i(\Delta\theta_i)^2
    \simeq
    g_lh_0a\int dx\,(\partial_x\theta)^2.
\end{equation}
In the normalization
\begin{equation}
    H_G
    =
    \frac1{2\pi}\int dx
    \left[
        A(\partial_x\theta)^2
        +B(\partial_x\phi)^2
    \right],
    \label{eq:S3_Gaussian_definition}
\end{equation}
this gives
\begin{equation}
    A_{\rm hop}=2\pi g_la\alpha_0\beta_0.
    \label{eq:S3_Ahop}
\end{equation}

The quadratic density dependence produces
\begin{align}
    H_{\rm hop,\phi}
    &=
    -2g_lh_2\sum_i(\delta n_i^{\rm sm})^2+\ldots
    \nonumber\\
    &=
    -\frac{2g_lh_2a}{\pi^2}
    \int dx\,(\partial_x\phi)^2+\ldots ,
\end{align}
so that within this smooth amplitude parametrization
\begin{equation}
    B_{\rm hop}=-\frac{4g_la}{\pi}h_2.
    \label{eq:S3_Bhop}
\end{equation}
Its sign is nonuniversal.

The harmonic products also identify commensurate
operators. A term in
$\mathcal A_i\mathcal S_{i+1}^\dagger$ contains
\begin{equation}
    e^{-i(\theta_{i+1}-\theta_i)}
    e^{2ip\Xi_i-2im\Xi_{i+1}}.
    \label{eq:S3_hopping_harmonic_product}
\end{equation}
Using
\begin{equation}
    \Xi_{i+1}
    =
    \Xi_i+\pi\rho_0a-a\partial_x\phi+\ldots ,
\end{equation}
the harmonic phase becomes
\begin{align}
    2ip\Xi_i-2im\Xi_{i+1}
    ={}&
    2i(p-m)\Xi_i-2im\pi\rho_0a
    \nonumber\\
    &+2ima\partial_x\phi+\ldots .
    \label{eq:S3_hopping_harmonic_phase}
\end{align}
At generic incommensurate filling, terms with $p\ne m$
oscillate. At unit filling the sectors $|p-m|=1$ can
contribute to the leading commensurate vertex,
\begin{equation}
    H_{\rm hop}^{\rm comm}
    \supset
    g_{u,{\rm hop}}\int dx\,\cos(2\phi),
    \label{eq:S3_hopping_umklapp}
\end{equation}
The amplitudes of these allowed contributions require ultraviolet matching.

\subsection{Projected QRM density interaction}
\label{subsec:S3_Q_density}

The density interaction is
\begin{equation}
    H_Q^{\rm LP}=V\sum_i\Qop_i\Qop_{i+1},
\end{equation}
with
\begin{equation}
    \Qop_i=2N_i-1+P_{0,i}.
    \label{eq:S3_Q_exact}
\end{equation}
The vacuum projector is retained in the matching.
The neutral-operator expansion gives
\begin{align}
    \Qop(x)
    ={}&
    \overline{\Qop}
    +Z_Q\delta n^{\rm sm}(x)
    +Y_Q:[\delta n^{\rm sm}(x)]^2:
    +\ldots
    \nonumber\\
    &+
    \sum_{p\geq1}
    \left[
        D_{Q,p}e^{2ip\Xi(x)}
        +D_{Q,p}^*e^{-2ip\Xi(x)}
    \right]+\ldots .
    \label{eq:S3_Q_expansion}
\end{align}
The coefficient $Z_Q$ is the overlap with the conserved
smooth density. When matching along a differentiable
family of uniform low-energy states, it can be expressed as
\begin{equation}
    Z_Q=\frac{\partial\overline{\Qop}}{\partial\bar n}.
\end{equation}
This is not a derivative of the discrete function $\Qop(N)$.
For $N=0,1,2$, $\Qop=1+\tfrac32\delta n+\tfrac12(\delta n)^2$ with $\delta n=N-1$; this restricted identity does not fix $Z_Q$.

Keeping the constant and linear smooth terms gives
\begin{align}
    \Qop_i\Qop_{i+1}
    ={}&
    \overline{\Qop}^{\,2}
    +\overline{\Qop}Z_Q
       (\delta n_i^{\rm sm}+\delta n_{i+1}^{\rm sm})
    \nonumber\\
    &+Z_Q^2\delta n_i^{\rm sm}\delta n_{i+1}^{\rm sm}
    +\ldots .
\end{align}
Discarding the constant and number-linear terms gives
\begin{equation}
    H_{Q,{\rm fs}}
    =
    VZ_Q^2\sum_i
    \delta n_i^{\rm sm}\delta n_{i+1}^{\rm sm}.
    \label{eq:S3_HQ_forward_lattice}
\end{equation}
Using Eq.~\eqref{eq:S3_delta_n},
\begin{equation}
    H_{Q,{\rm fs}}
    \simeq
    \frac{VZ_Q^2a}{\pi^2}\int dx\,
    \partial_x\phi(x)\partial_x\phi(x+a).
\end{equation}
Taylor expansion and periodicity eliminate the first-derivative correction, $\int dx\,(\partial_x\phi)(\partial_x^2\phi)=0$, leaving
\begin{equation}
    H_{Q,{\rm fs}}
    =
    \frac{VZ_Q^2a}{\pi^2}
    \int dx\,(\partial_x\phi)^2+\ldots ,
    \label{eq:S3_HQ_forward}
\end{equation}
and
\begin{equation}
    \delta B_{Q,{\rm fs}}
    =
    \frac{2VaZ_Q^2}{\pi}.
    \label{eq:S3_deltaBQ}
\end{equation}
This contribution is positive for $V>0$ and nonzero $Z_Q$.

Nonlinear smooth terms must be distinguished from this
identified contribution. For example,
$\overline{\Qop}Y_Q[
(\delta n_i^{\rm sm})^2+
(\delta n_{i+1}^{\rm sm})^2]$ gives, at this matching level,
\begin{equation}
    \delta B_{Q,{\rm nl}}
    =
    \frac{4Va}{\pi}\overline{\Qop}Y_Q.
\end{equation}
Its sign is not fixed; oscillatory terms also renormalize the stiffness.

At unit filling, products of the constant component with
the first harmonic can contribute to
\begin{equation}
    H_Q^{\rm comm}
    \supset g_{u,Q}\int dx\,\cos(2\phi),
    \label{eq:S3_Q_umklapp}
\end{equation}
Harmonic products generate smooth terms and higher vertices; the full density correction is denoted by $\delta B_Q$.

\subsection{Resonant pair transfer}
\label{subsec:S3_pair}

Define the directly projected operator
\begin{equation}
    \mathcal P_i
    \equiv P_-a_i^2P_-
    =
    \sum_{n\geq2}q_nX_i^{n-2,n}.
    \label{eq:S3_pair_operator}
\end{equation}
The projected matrix elements give
\begin{equation}
    [N_i,\mathcal P_i]=-2\mathcal P_i.
    \label{eq:S3_pair_charge}
\end{equation}
The pair Hamiltonian is
\begin{equation}
    H_{\rm pair}^{\rm LP}
    =
    V\sum_i
    \left(
        \mathcal P_i\mathcal P_{i+1}^\dagger
        +\mathcal P_i^\dagger\mathcal P_{i+1}
    \right).
    \label{eq:S3_Hpair_compact}
\end{equation}

Because $\mathcal P_i\ne\mathcal A_i^2$, its amplitude must be matched independently.

Its continuum expansion is
\begin{equation}
    \mathcal P(x)
    =
    e^{2i\theta(x)}
    \sum_{p\in\mathbb Z}P_pe^{2ip\Xi(x)}
    +\ldots .
    \label{eq:S3_pair_bosonization}
\end{equation}
Keeping the smooth component,
\begin{equation}
    \mathcal P_i\simeq C(\nu_i)e^{2i\theta_i},
    \label{eq:S3_pair_smooth}
\end{equation}
gives, for real smooth amplitudes,
\begin{equation}
    H_{\rm pair}^{\rm sm}
    \simeq
    2V\sum_i C(\nu_i)C(\nu_{i+1})
    \cos[2(\theta_{i+1}-\theta_i)].
    \label{eq:S3_Hpair_smooth}
\end{equation}
For complex amplitudes the product is replaced by the
appropriate real part; the uniform leading coefficient
is $|C_0|^2$.

Expand
\begin{equation}
    C(\nu)
    =
    C_0+C_1\delta n+\frac12C_2(\delta n)^2+\ldots .
    \label{eq:S3_C_density_expansion}
\end{equation}
Using the bond-midpoint phase expansion,
\begin{align}
    \cos(2\Delta\theta_i)
    &=
    1-2(\Delta\theta_i)^2
      +\frac23(\Delta\theta_i)^4+\ldots
    \nonumber\\
    &=
    1-2a^2(\partial_x\theta)^2
      +\text{higher-gradient terms}.
    \label{eq:S3_pair_cos_expansion}
\end{align}
Therefore
\begin{equation}
    H_{\rm pair,\theta}
    =
    -4V|C_0|^2a
    \int dx\,(\partial_x\theta)^2+\ldots ,
    \label{eq:S3_Hpair_theta}
\end{equation}
and
\begin{equation}
    \delta A_{\rm pair}^{(0)}
    =
    -8\pi Va|C_0|^2.
    \label{eq:S3_deltaApair}
\end{equation}
This leading contribution is negative for $V>0$ and nonzero $C_0$ about the uniform liquid.

For real amplitudes,
\begin{equation}
    C(\nu_i)C(\nu_{i+1})
    \simeq
    C_0^2+2C_0C_1\delta n_i^{\rm sm}
    +D_2(\delta n_i^{\rm sm})^2+\ldots ,
\end{equation}
where
\begin{equation}
    D_2=C_1^2+C_0C_2.
    \label{eq:S3_D2}
\end{equation}
The density contribution is
\begin{align}
    H_{\rm pair,\phi}^{\rm amp}
    &=
    2VD_2\sum_i(\delta n_i^{\rm sm})^2+\ldots
    \nonumber\\
    &=
    \frac{2VD_2a}{\pi^2}
    \int dx\,(\partial_x\phi)^2+\ldots ,
\end{align}
so
\begin{equation}
    \delta B_{\rm pair}^{\rm amp}
    =\frac{4Va}{\pi}D_2.
    \label{eq:S3_Bpair_amp}
\end{equation}
For complex amplitudes,
$D_2=|C_1|^2+\operatorname{Re}(C_0^*C_2)$.
This coefficient has no symmetry-fixed sign.

The mixed gradient $(\partial_x\phi)(\partial_x\theta)^2$ and quartic phase gradient have dimensions three and four and are irrelevant near the Gaussian fixed point.
A harmonic bond product contains
\begin{equation}
    e^{-2i(\theta_{i+1}-\theta_i)}
    e^{2ip\Xi_i-2im\Xi_{i+1}}.
    \label{eq:S3_pair_harmonic_product}
\end{equation}
The same momentum-selection argument as for single-polariton
transfer allows $|p-m|=1$ contributions to
\begin{equation}
    H_{\rm pair}^{\rm comm}
    \supset
    g_{u,{\rm pair}}\int dx\,\cos(2\phi),
    \label{eq:S3_pair_umklapp}
\end{equation}
and higher differences generate higher harmonics.

A local $\cos(2\theta)$ changes total charge and violates the exact $U(1)$ symmetry. Pair transfer is neutral, depending only on the phase difference.

\subsection{Local stability of the uniform single-polariton liquid}
\label{subsec:S3_pair_stability}

Holding the leading smooth density amplitudes fixed, define
\begin{equation}
    J_1=2g_l\alpha_0\beta_0>0,
    \qquad
    J_2=2V|C_0|^2.
\end{equation}
For a uniform phase difference $\delta$, the bond energy is
\begin{equation}
    E_{\rm bond}(\delta)
    =
    -J_1\cos\delta+J_2\cos(2\delta).
    \label{eq:S3_bond_energy}
\end{equation}
Its expansion is
\begin{equation}
    E_{\rm bond}
    =
    {\rm const.}
    +\frac12(J_1-4J_2)\delta^2+O(\delta^4).
    \label{eq:S3_bond_expansion}
\end{equation}
Thus the uniform configuration has positive curvature
within this approximation if
\begin{equation}
    J_1>4J_2.
    \label{eq:S3_uniform_stability}
\end{equation}
Indeed,
\begin{equation}
    \frac{dE_{\rm bond}}{d\delta}
    =
    \sin\delta\,[J_1-4J_2\cos\delta],
\end{equation}
so additional stationary points satisfying
\begin{equation}
    \cos\delta=\frac{J_1}{4J_2}
\end{equation}
appear when $J_2>J_1/4$.

This is a fixed-amplitude local stability criterion, not a many-body phase boundary; the full Gaussian stiffnesses must remain positive.

\subsection{Gaussian theory and the effect of the QRM}
\label{subsec:S3_gaussian_assembly}

Collecting the smooth quadratic terms gives
\begin{equation}
    H_G
    =
    \frac1{2\pi}\int dx
    \left[
        A(\partial_x\theta)^2
        +B(\partial_x\phi)^2
    \right],
    \label{eq:S3_HG_final}
\end{equation}
with schematic matching
\begin{align}
    A
    &=
    A_{\rm hop}
    +\delta A_{\rm pair}^{(0)}
    +\delta A_{\rm uv}+\ldots ,
    \label{eq:S3_A_full}\\
    B
    &=
    B_{\rm loc}+B_{\rm hop}
    +\delta B_Q+\delta B_{\rm pair}+\ldots .
    \label{eq:S3_B_full}
\end{align}
The full stiffnesses have dimensions of energy times length; individual matching contributions are prescription dependent.

In the stable liquid, define
\begin{equation}
    u=\sqrt{AB},
    \qquad
    K=\sqrt{\frac AB}.
    \label{eq:S3_uK}
\end{equation}
Then $A=uK$ and $B=u/K$, and
\begin{equation}
    H_{\rm TLL}
    =
    \frac{u}{2\pi}\int dx
    \left[
        K(\partial_x\theta)^2
        +K^{-1}(\partial_x\phi)^2
    \right].
    \label{eq:S3_TLL}
\end{equation}
Here $u$ is the sound velocity and $K$ is dimensionless.
A term proportional to
$(\partial_x\phi)(\partial_x\theta)$ is absent in the
time-reversal-symmetric, zero-current liquid: density
is even under time reversal, whereas the phase gradient
is odd.

The explicitly identified smooth QRM terms satisfy
\begin{equation}
    \delta B_{Q,{\rm fs}}>0,
    \qquad
    \delta A_{\rm pair}^{(0)}<0
    \label{eq:S3_QRM_signs}
\end{equation}
when their respective overlaps are nonzero.
For a small variation,
\begin{equation}
    \frac{\delta K}{K}
    =
    \frac12\left(
        \frac{\delta A}{A}-\frac{\delta B}{B}
    \right).
\end{equation}
At fixed amplitudes both identified contributions lower $K$. Other renormalizations affect its full dependence on $V$; matching-scale coefficients also differ from infrared values.

\subsection{Commensurability and the sine-Gordon theory}
\label{subsec:S3_commensurability}

A harmonic $r$ is nonoscillatory on the lattice when its momentum equals a reciprocal lattice vector~\cite{Giamarchi2003}:
\begin{equation}
    2\pi r\rho_0=\frac{2\pi m}{a},
    \qquad
    r\bar n=m\in\mathbb Z.
\end{equation}
At unit filling the leading harmonic is $r=1$. A constant shift of $\phi$ makes its coefficient real,
\begin{equation}
    H_u=g_u\int dx\,\cos(2\phi).
    \label{eq:S3_Hu}
\end{equation}
Microscopically one may schematically separate
\begin{equation}
    g_u
    =
    g_{u,{\rm loc}}
    +g_{u,{\rm hop}}
    +g_{u,Q}
    +g_{u,{\rm pair}}+\ldots .
    \label{eq:S3_gu_total}
\end{equation}
This decomposition is schematic; the vertex is symmetry allowed already at $V=0$.

The compactness interpretation is consistent with this
operator analysis. With $\phi\equiv\phi+\pi$,
\begin{equation}
    e^{2i\phi(x_0)}\theta(x)e^{-2i\phi(x_0)}
    =
    \theta(x)-\pi\operatorname{sgn}(x-x_0).
\end{equation}
The vertex inserts a $2\pi$ phase slip; the two orientations give the cosine. Its fugacity depends on microscopic core physics.

The resulting Hamiltonian is
\begin{equation}
    H_{\rm SG}
    =
    \frac{u}{2\pi}\int dx
    \left[
        K(\partial_x\theta)^2
        +K^{-1}(\partial_x\phi)^2
    \right]
    +g_u\int dx\,\cos(2\phi)+\ldots .
    \label{eq:S3_SG}
\end{equation}
Here $g_u$ has dimensions of energy per length.

To obtain the Euclidean action, introduce
\begin{equation}
    \Pi_\phi(x)=\frac{\partial_x\theta(x)}{\pi},
    \qquad
    [\phi(x),\Pi_\phi(y)]=i\delta(x-y).
\end{equation}
In the Euclidean phase-space path integral,
\begin{equation}
    S_{\rm ph}
    =
    \int d\tau dx\left[
        -i\Pi_\phi\partial_\tau\phi
        +\frac{\pi A}{2}\Pi_\phi^2
        +\frac{B}{2\pi}(\partial_x\phi)^2
    \right].
\end{equation}
Completing the square,
\begin{align}
    \frac{\pi A}{2}\Pi_\phi^2
    -i\Pi_\phi\partial_\tau\phi
    ={}&
    \frac{\pi A}{2}
    \left(
        \Pi_\phi-\frac{i\partial_\tau\phi}{\pi A}
    \right)^2
    \nonumber\\
    &+\frac{(\partial_\tau\phi)^2}{2\pi A}.
\end{align}
Integrating over $\Pi_\phi$ gives
\begin{align}
    S_0
    &=
    \frac1{2\pi}\int d\tau dx
    \left[
        A^{-1}(\partial_\tau\phi)^2
        +B(\partial_x\phi)^2
    \right]
    \nonumber\\
    &=
    \frac1{2\pi K}\int d\tau dx
    \left[
        \frac1u(\partial_\tau\phi)^2
        +u(\partial_x\phi)^2
    \right].
    \label{eq:S3_action}
\end{align}

With $\mathbf r=(x,u\tau)$, the isotropic action is $S_0=(2\pi K)^{-1}\int d^2r\,(\nabla\phi)^2$. Introduce a short-distance cutoff $a_0$.
In two-dimensional Fourier space,
\begin{equation}
    \langle\phi(\mathbf p)\phi(\mathbf p')\rangle_0
    =
    (2\pi)^2\delta^{(2)}(\mathbf p+\mathbf p')
    \frac{\pi K}{p^2}.
\end{equation}
Consequently,
\begin{align}
    \left\langle[\phi(\mathbf r)-\phi(0)]^2\right\rangle_0
    &=
    2\pi K\int\frac{d^2p}{(2\pi)^2}
    \frac{1-\cos(\mathbf p\cdot\mathbf r)}{p^2}
    \nonumber\\
    &=
    K\ln\frac{|\mathbf r|}{a_0}+O(1).
\end{align}
The Gaussian identity for normal-ordered vertices gives
\begin{align}
    \left\langle
        e^{i\alpha\phi(\mathbf r)}
        e^{-i\alpha\phi(0)}
    \right\rangle_0
    &\propto
    \exp\left[
        -\frac{\alpha^2}{2}
        \left\langle[\phi(\mathbf r)-\phi(0)]^2\right\rangle_0
    \right]
    \nonumber\\
    &\propto
    \left(\frac{a_0}{|\mathbf r|}\right)^{\alpha^2K/2}.
\end{align}
Since a two-point function scales as
$|\mathbf r|^{-2\Delta}$,
\begin{equation}
    \Delta[e^{i\alpha\phi}]
    =\frac{\alpha^2K}{4},
    \label{eq:S3_phi_vertex_dim}
\end{equation}
and
\begin{equation}
    \Delta[\cos(2\phi)]=K.
    \label{eq:S3_cos2_dim}
\end{equation}
The cosine is irrelevant for $K>2$ and relevant for $K<2$ near the Gaussian line. At marginality its flow must be treated together with $K$.

For completeness, write the isotropic perturbation as
\begin{equation}
    S_u
    =
    \frac{\widetilde y}{a_0^2}
    \int d^2r\,\cos(2\phi),
    \qquad
    \widetilde y=\frac{g_ua_0^2}{u}.
\end{equation}
Split $\phi=\phi_<+\phi_>$ and integrate a thin momentum
shell $\Lambda e^{-dl}<|\mathbf p|<\Lambda$:
\begin{equation}
    \langle\phi_>^2\rangle_0
    =
    \pi K\int_{\rm shell}
    \frac{d^2p}{(2\pi)^2p^2}
    =\frac K2\,dl.
\end{equation}
Therefore
\begin{equation}
    \left\langle
        \cos[2(\phi_<+\phi_>)]
    \right\rangle_>
    =
    e^{-Kdl}\cos(2\phi_<).
\end{equation}
Rescaling the area contributes $e^{2dl}$, yielding
\begin{equation}
    \frac{d\widetilde y}{dl}
    =(2-K)\widetilde y+\ldots .
\end{equation}

At second order the connected cumulant is
\begin{equation}
    \delta S^{(2)}
    =
    -\frac12\left(
        \langle S_u^2\rangle_>
        -\langle S_u\rangle_>^2
    \right).
\end{equation}
The neutral short-distance operator product contains
\begin{align}
    &\cos[2\phi(\mathbf R+\mathbf s/2)]
     \cos[2\phi(\mathbf R-\mathbf s/2)]
    \nonumber\\
    &\quad\supset
    \frac12
    \left(\frac{a_0}{|\mathbf s|}\right)^{2K}
    \left[
        1-2s_\mu s_\nu
        (\partial_\mu\phi)(\partial_\nu\phi)+\ldots
    \right].
\end{align}
Angular averaging replaces $s_\mu s_\nu$ by
$s^2\delta_{\mu\nu}/2$. Together with the minus sign in
the cumulant, this gives a positive correction to the
coefficient of $(\nabla\phi)^2$, increasing $1/K$.
The non-neutral product also generates the higher
harmonic $\cos(4\phi)$.

Rescaling the coupling to the conventional normalization yields
\begin{align}
    \frac{dK}{dl}
    &=-\frac12K^2y^2+\ldots ,
    \label{eq:S3_RG_K}\\
    \frac{dy}{dl}
    &=(2-K)y+\ldots .
    \label{eq:S3_RG_y}
\end{align}
Near $K=2$, put $X=K-2$ and $Y=\sqrt2\,y$. To leading
order,
\begin{equation}
    \frac{dX}{dl}=-Y^2,\qquad
    \frac{dY}{dl}=-XY,
\end{equation}
so
\begin{equation}
    \frac{d}{dl}(X^2-Y^2)=0.
\end{equation}
These are the BKT flows. The critical separatrix
approaches $X=Y=0$, giving
\begin{equation}
    K_c=2.
    \label{eq:S3_Kc}
\end{equation}
This is the infrared value on the gapless side, not a criterion for the approximate bare stiffness ratio.

On the strong-coupling side, the cosine pins $\phi$.
Adjacent minima are separated by $\pi$, independently
of the sign of $g_u$. Since
\begin{equation}
    \delta N_{\rm tot}
    =
    -\frac1\pi[\phi(\mathcal L)-\phi(0)],
\end{equation}
a soliton with $|\Delta\phi|=\pi$ carries one unit of
polariton charge. Its finite energy produces the
commensurate charge gap. For a generic tuning path through
the BKT boundary,
\begin{equation}
    \xi\sim a_0\exp\left(\frac{b}{\sqrt{|t|}}\right),
    \qquad
    \Delta_c\sim\frac{u}{\xi},
\end{equation}
where $t$ measures distance from the transition and $b$
is nonuniversal.

Higher harmonics have dimension $r^2K$; $\cos(4\phi)$ is irrelevant at the ordinary BKT fixed point.

\subsection{Correlation exponents and the structure-factor estimator}
\label{subsec:S3_observables}

Integrating out the density field instead gives the dual
Gaussian action
\begin{equation}
    S_\theta
    =
    \frac{K}{2\pi}\int d\tau dx
    \left[
        \frac1u(\partial_\tau\theta)^2
        +u(\partial_x\theta)^2
    \right].
\end{equation}
Hence
\begin{equation}
    \left\langle[\theta(\mathbf r)-\theta(0)]^2\right\rangle_0
    =
    \frac1K\ln\frac{|\mathbf r|}{a_0}+O(1),
\end{equation}
and
\begin{equation}
    \Delta[e^{iq\theta}]=\frac{q^2}{4K}.
    \label{eq:S3_theta_vertex_dim}
\end{equation}
For nonzero leading smooth operator amplitudes,
\begin{equation}
    G_1(r)\sim r^{-1/(2K)},
    \label{eq:S3_G1}
\end{equation}
and
\begin{equation}
    G_2(r)\sim r^{-2/K}.
    \label{eq:S3_G2}
\end{equation}
Pair correlations decay faster asymptotically in the ordinary TLL; logarithmic corrections can occur at criticality.

We next derive the structure-factor normalization.
For physical wave number $k$, define the continuum
Fourier transform of $\delta\rho=-\partial_x\phi/\pi$.
The Gaussian propagator is
\begin{equation}
    G_\phi(k,\omega)
    =
    \frac{\pi Ku}{\omega^2+u^2k^2}.
\end{equation}
At equal time,
\begin{equation}
    \int\frac{d\omega}{2\pi}\,
    G_\phi(k,\omega)
    =
    \frac{\pi K}{2|k|}.
\end{equation}
Therefore the density structure factor per physical
length is
\begin{equation}
    \mathcal S_\rho(k)
    \equiv
    \frac1{\mathcal L}
    \langle\delta\rho_k\delta\rho_{-k}\rangle
    =
    \frac{k^2}{\pi^2}\frac{\pi K}{2|k|}
    =
    \frac{K|k|}{2\pi}.
\end{equation}

For the ED observable we instead use dimensionless lattice
momentum $q=ka$, conjugate to the cell index:
\begin{equation}
    D_q=\sum_{j=1}^{L}e^{-iqj}(N_j-\bar n),
    \qquad
    S(q)=\frac1L\langle D_qD_{-q}\rangle.
\end{equation}
At long wavelength,
$D_q\simeq\int dx\,e^{-ikx}\delta\rho(x)$, so
\begin{equation}
    S(q)
    =
    a\mathcal S_\rho(k)
    =
    \frac{K}{2\pi}|q|+o(|q|).
    \label{eq:S3_Sq}
\end{equation}
The remainder includes marginal logarithms.
Thus
\begin{equation}
    K
    =
    2\pi\lim_{q\to0}\frac{S(q)}{|q|}.
    \label{eq:S3_K_from_S}
\end{equation}
For a periodic chain of $L$ cells,
\begin{equation}
    q_{\min}=\frac{2\pi}{L},
    \qquad
    k_{\min}=\frac{2\pi}{La}.
\end{equation}
The finite-size estimator is
\begin{equation}
    K_S(L)
    =
    2\pi\frac{S(q_{\min})}{q_{\min}}
    =
    LS(2\pi/L).
    \label{eq:S3_KS}
\end{equation}
It approaches the infrared Luttinger parameter in the
gapless regime as the thermodynamic limit is taken.
Finite-size corrections, including slow BKT logarithms,
remain at the sizes accessible to ED. Accordingly,
$K_S(L)=2$ defines a finite-size pseudocritical crossing,
not an exact thermodynamic transition point.

\section{Exact-diagonalization implementation and numerical checks}
\label{sec:supp_ed}

Sparse exact diagonalization is performed in fixed-number sectors of Eq.~\eqref{supp:eq:HLP_complete}.

\subsection{Fixed-number basis and local cutoff}

For a periodic chain of $L$ JC cells we use the occupation
basis
\begin{equation}
    \ket{\bm n}
    =
    \ket{n_1,n_2,\ldots,n_L},
\end{equation}
subject to
\begin{equation}
    0\leq n_i\leq n_{\max},
    \qquad
    \sum_{i=1}^{L}n_i=N_{\rm tot}.
    \label{eq:S4_basis_constraint}
\end{equation}
Unit filling corresponds to $N_{\rm tot}=L$; the numerical occupation cutoff is checked below.

The onsite contribution is diagonal,
\begin{equation}
    \bra{\bm n}
    H_{\rm loc}^{\rm LP}
    \ket{\bm n}
    =
    \sum_i
    \varepsilon_{n_i},
\end{equation}
with $\varepsilon_n=g_r(n-\sqrt n)$.
The projected density interaction is also diagonal:
\begin{equation}
    \bra{\bm n}
    H_Q^{\rm LP}
    \ket{\bm n}
    =
    V
    \sum_i
    \Qop(n_i)\Qop(n_{i+1}),
    \label{eq:S4_density_diag}
\end{equation}
Here $\Qop(n)$ is given by Eq.~\eqref{supp:eq:Q_eigenvalues}.

For an oriented bond $(i,i+1)$, the single-polariton hopping
matrix element is
\begin{equation}
    \bra{\ldots,m-1,n+1,\ldots}
    H_{\rm hop}^{\rm LP}
    \ket{\ldots,m,n,\ldots}
    =
    -g_l t_m k_{n+1},
    \label{eq:S4_hop_element}
\end{equation}
provided $m\geq1$.  The Hermitian-conjugate process is inserted
independently.

Similarly, pair transfer gives
\begin{equation}
    \bra{\ldots,m-2,n+2,\ldots}
    H_{\rm pair}^{\rm LP}
    \ket{\ldots,m,n,\ldots}
    =
    V q_m q_{n+2},
    \label{eq:S4_pair_element}
\end{equation}
for $m\geq2$.  Equations~\eqref{eq:S4_hop_element} and
\eqref{eq:S4_pair_element} are implemented directly rather
than through canonical bosonic ladder factors.

The Hamiltonian is assembled as a sparse matrix in each fixed
$N_{\rm tot}$ sector and its lowest eigenstates are obtained
with sparse iterative diagonalization.

\subsection{Structure factor and finite-size Luttinger parameter}

Set the lattice spacing to unity and define
\begin{equation}
    D_q
    =
    \sum_{j=1}^{L}
    e^{iqj}(N_j-1),
\end{equation}
and
\begin{equation}
    S(q)
    =
    \frac1L
    \langle D_qD_{-q}\rangle.
    \label{eq:S4_structure_factor}
\end{equation}
Using Eq.~\eqref{eq:S3_Sq}, the smallest momentum gives~\cite{Ejima2011}
\begin{equation}
    K_S(L)
    =
    2\pi
    \frac{S(q_{\min})}{q_{\min}}
    =
    LS(2\pi/L),
    \qquad
    q_{\min}=\frac{2\pi}{L}.
    \label{eq:S4_KS}
\end{equation}
Reference~\cite{Ejima2011} uses the inverse convention,
$K_b=1/K$, for the Luttinger parameter.

When $K_S=2$ lies between two evaluated points
$(x_1,K_1)$ and $(x_2,K_2)$, the reported pseudocrossing is
obtained by linear interpolation,
\begin{equation}
    x_c
    =
    x_1
    +
    \frac{2-K_1}{K_2-K_1}
    (x_2-x_1),
    \label{eq:S4_interpolation}
\end{equation}
where $x$ denotes either $V/U$ at fixed $g_l/U$ or $g_l/U$
at fixed $V/U$.  Because BKT finite-size drift is logarithmically
slow, these interpolated values are used only as finite-size
pseudocritical crossings.

\subsection{Canonical charge gap}

The finite-size charge scale is evaluated from ground-state
energies in neighboring conserved-number sectors,
\begin{equation}
    \Delta_c(L)
    =
    E_0(N+1)
    +
    E_0(N-1)
    -
    2E_0(N),
    \qquad
    N=L.
    \label{eq:S4_charge_gap}
\end{equation}
At a gapless critical point $\Delta_c\propto L^{-1}$ up to finite-size corrections.

\subsection{Twisted boundary conditions and hydrodynamic estimate}

A uniform twist $\Phi$ multiplies forward single and pair transfer by the phases
\begin{align}
    \mathcal A_i\mathcal S_{i+1}^{\dagger}
    &\rightarrow
    e^{i\Phi/L}
    \mathcal A_i\mathcal S_{i+1}^{\dagger},
    \\
    \mathcal P_i\mathcal P_{i+1}^{\dagger}
    &\rightarrow
    e^{2i\Phi/L}
    \mathcal P_i\mathcal P_{i+1}^{\dagger},
\end{align}
with the Hermitian-conjugate processes carrying the opposite
phases.

For sufficiently small $\Phi$,
\begin{equation}
    E_0(\Phi)-E_0(0)
    =
    \frac{\rho_s}{2L}\Phi^2
    +
    O(\Phi^4),
    \label{eq:S4_twist_energy}
\end{equation}
which defines the finite-size stiffness $\rho_s$.

Using
\begin{equation}
    \kappa_L
    \simeq
    \frac{1}{L\Delta_c},
\end{equation}
the corresponding hydrodynamic estimator is
\begin{equation}
    K_{\rm hydro}
    =
    \pi\sqrt{\rho_s\kappa_L}.
    \label{eq:S4_Khydro}
\end{equation}

\subsection{Internal consistency tests}

We check Hermiticity, number conservation, translation invariance, bond matrix elements and evenness of $E_0(\Phi)$. Independent normalization and microscopic comparisons are given below.

\section{Convergence, benchmarks, and independent BKT diagnostics}
\label{sec:supp_checks}

\subsection{Local-cutoff convergence}

The projected finite-size calculations reported in the main text use $n_{\max}=5$.  We explicitly compared this cutoff with
$n_{\max}=6$ in the transition window.  The resulting changes
satisfy
\begin{equation}
    |\Delta K_S|
    \lesssim
    3.5\times10^{-6},
\end{equation}
and
\begin{equation}
    |\Delta(E_0/L)|
    \lesssim
    1.2\times10^{-8}U.
\end{equation}
The reported projected data are converged with respect to this cutoff in the tested window.

\subsection{Bare-MCJC benchmark}

For the bare chain, the projected $K_S=2$ crossings for $L=4,6,8,10,12$ are $0.9437,0.8970,0.9048,0.9184,0.9313$ in units of $g_l/U$.

The thermodynamic MCJC benchmark~\cite{Xue2017},
\begin{equation}
    (g_l/g_r)_c\simeq0.579
\end{equation}
corresponds, through
\begin{equation}
    U=(2-\sqrt2)g_r,
\end{equation}
to
\begin{equation}
    (g_l/U)_c\simeq0.988.
\end{equation}
The literature estimate refers to the thermodynamic unprojected model. The projected sequence is nonmonotonic at small sizes and neither it nor the microscopic sequence in Sec.~\ref{subsec:S9_bench} establishes convergence to the literature value.
\subsection{Interaction-driven crossings at fixed hopping}

At fixed
\begin{equation}
    g_l/U=1.2,
\end{equation}
increasing the QRM strength drives the projected estimator $K_S$ downward through two. Interpolation between neighboring ED points gives
\begin{table}[ht]
\caption{
Projected-model finite-size $K_S=2$ pseudocrossings at $g_l/U=1.2$.
The charge-gap entries are evaluated at the corresponding
size-dependent crossing.
}
\label{tab:S5_V_crossings}
\begin{ruledtabular}
\begin{tabular}{cccc}
$L$ & $(V/U)_{K_S=2}$ & $\Delta_c/U$ & $L\Delta_c/U$\\
\hline
6  & 0.045185 & 0.290044 & 1.74027\\
8  & 0.040043 & 0.214689 & 1.71751\\
10 & 0.036372 & 0.169964 & 1.69964\\
12 & 0.033615 & --- & ---
\end{tabular}
\end{ruledtabular}
\end{table}

For $L=12$ the basis contains $1{,}203{,}632$ states; only the targeted crossing was calculated. The near constancy of $L\Delta_c$ for the other sizes is consistent with a critical finite-size charge scale, not a test of the BKT essential singularity.
\subsection{Hydrodynamic consistency}
\label{subsec:S5_hydro}

$K_{\rm hydro}$ decreases with $V$ along with $K_S$; the independent energy-response coefficients are given in Sec.~\ref{subsec:S9_hydro}.
As an independent normalization test, the same stiffness and
compressibility procedure was applied to a half-filled
hard-core-boson chain, where the thermodynamic result is
\begin{equation}
    K=1.
\end{equation}
The corresponding finite-size values are
\begin{equation}
    K_{\rm hydro}
    =
    1.00645,\ 1.00412,\ 1.00286,\ 1.00210
\end{equation}
for $L=8,10,12,14$, respectively.  Their convergence toward
unity confirms the normalization used in
Eq.~\eqref{eq:S4_Khydro}.

\subsection{Single- and pair-polariton correlations}
\label{subsec:S5_paircorr}

The asymptotic single- and pair-polariton correlation exponents of the ordinary one-component TLL are given in Sec.~\ref{subsec:S3_observables}. A comparison at one separation cannot determine these exponents or exclude a paired liquid. We do not use finite-distance coherence data as evidence for the phase identification.

\subsection{Physical staggered-density channel}

The physical staggered-density operator is
\begin{equation}
D_\pi=\sum_j(-1)^j(N_j-1).
\label{eq:S5_Dpi}
\end{equation}
It is not an independent relative mode. Define $\Delta_{\rm stag}$ as the lowest excitation energy carrying appreciable weight under $D_\pi$. At the size-dependent pseudocrossings:
\begin{table}[ht]
\caption{
Separation of the long-wavelength charge scale and the
physical staggered-density spectral scale at the
$K_S=2$ pseudocrossings.
}
\label{tab:S5_pi_scale}
\begin{ruledtabular}
\begin{tabular}{ccccc}
$L$
&
$\Delta_c/U$
&
$\Delta_{\rm stag}/U$
&
$\Delta_{\rm stag}/\Delta_c$
&
$S(\pi)/L$
\\
\hline
6
&
0.290044
&
1.879496
&
6.480
&
0.132448
\\
8
&
0.214689
&
1.868009
&
8.701
&
0.099560
\\
10
&
0.169964
&
1.865914
&
10.978
&
0.079738
\end{tabular}
\end{ruledtabular}
\end{table}

The staggered scale stays near $1.87U$ while $S(\pi)/L$ and the charge scale decrease with size. This disfavors a period-two instability in the sampled window, without excluding other phases in the thermodynamic limit.

\section{Complete finite-size BKT boundary and QRM decomposition}
\label{sec:supp_boundary}

\subsection{Full finite-size pseudocritical boundary}

For each fixed $V/U$, we determine the value of $g_l/U$ at
which
\begin{equation}
    K_S[(g_l/U)_c,V/U,L]=2.
    \label{eq:S6_boundary_condition}
\end{equation}
The crossings are obtained with the interpolation procedure in
Eq.~\eqref{eq:S4_interpolation}.  The complete set used to
construct the boundary in the main text is listed in
Table~\ref{tab:S6_full_boundary}.

\begin{table}[ht]
\caption{
Finite-size $K_S=2$ pseudocritical boundary in the
$(g_l/U,V/U)$ plane.
}
\label{tab:S6_full_boundary}
\begin{ruledtabular}
\begin{tabular}{ccccc}
$V/U$ & $L=6$ & $L=8$ & $L=10$ & $L=12$\\
\hline
0.00 & 0.897063 & 0.904825 & 0.918375 & 0.931321\\
0.01 & 0.961435 & 0.975857 & 0.993311 & 1.008901\\
0.02 & 1.027459 & 1.048805 & 1.070289 & 1.088605\\
0.03 & 1.095037 & 1.123468 & 1.149090 & 1.170122\\
0.04 & 1.163829 & 1.199673 & 1.229501 & 1.253380\\
0.05 & 1.233904 & 1.277241 & 1.311331 & 1.337953\\
0.06 & 1.305123 & 1.356070 & 1.394461 & 1.423843
\end{tabular}
\end{ruledtabular}
\end{table}

At $L=12$ the endpoint displacement is $(1.423843-0.931321)/0.931321=52.88\%$. It is a finite-size projected-model result.

\subsection{Density-only control versus full resonant QRM}

To isolate the effect of resonant pair exchange, we compare
\begin{align}
    H_{\rm bare}
    &=
    H_{\rm loc}^{\rm LP}
    +
    H_{\rm hop}^{\rm LP},
    \\
    H_{\rm dens}
    &=
    H_{\rm bare}
    +
    H_Q^{\rm LP},
    \\
    H_{\rm full}
    &=
    H_{\rm bare}
    +
    H_Q^{\rm LP}
    +
    H_{\rm pair}^{\rm LP}.
\end{align}
We use the density-only Hamiltonian as a numerical control;
the complete equal-frequency QRM model also includes pair transfer.

At $V/U=0.06$ the three pseudocritical boundaries are
\begin{table}[ht]
\caption{
Nested-model $K_S=2$ pseudocrossings at $V/U=0.06$.
The last column is the incremental pair-exchange fraction
defined in Eq.~\eqref{eq:S6_fpair}.
}
\label{tab:S6_decomposition}
\begin{ruledtabular}
\begin{tabular}{ccccc}
$L$
&
bare
&
density only
&
full QRM
&
$f_{\rm pair}$
\\
\hline
6
&
0.897063
&
1.040603
&
1.305123
&
0.648
\\
8
&
0.904825
&
1.077094
&
1.356070
&
0.618
\\
10
&
0.918375
&
1.106033
&
1.394461
&
0.606
\\
12
&
0.931321
&
1.128831
&
1.423843
&
0.599
\end{tabular}
\end{ruledtabular}
\end{table}

For each size define
\begin{equation}
    f_{\rm pair}
    =
    \frac{
        (g_l/U)_c^{\rm full}
        -
        (g_l/U)_c^{\rm dens}
    }{
        (g_l/U)_c^{\rm full}
        -
        (g_l/U)_c^{\rm bare}
    }.
    \label{eq:S6_fpair}
\end{equation}
For $L=12$ the density-only shift is $0.197510$ and the additional pair-induced shift is $0.295012$, giving $f_{\rm pair}=0.599$. This is a nested-model boundary increment, not an additive decomposition of the many-body energy.

\section{Strong-coupling expansion of the canonical charge gap}
\label{sec:supp_sc_gap}

We expand about isolated JC cells on periodic rings ($L\geq6$), subtracting $(\omega-g_r)N_{\rm tot}$:
\begin{equation}
 H=H_{\rm JC}^{(0)}+W,\qquad W=g_l T+V_dD+V_pR,
 \label{eq:S8_pert}
\end{equation}
where
\begin{align}
 T&=\sum_i(a_i\sigma_{i+1}^++\hc),\\
 D&=4\sum_i n_i^c n_{i+1}^c,\\
 R&=\sum_i(a_i^2a_{i+1}^{\dagger2}+\hc).
\end{align}
The physical QRM has $V_d=V_p=V$. The expansion follows weak-coupling rays with $g_l>0$; both branches enter the microscopic calculation, only the lower branch the projected one.

\subsection{Local matrix elements including both branches}
\label{subsec:S8_matrix}

For $n\geq1$ and $s=\pm1$, the shifted local energies are
\begin{equation}
 e_{n,s}=g_r(n+s\sqrt n),\qquad e_0=0.
\end{equation}
Using Eq.~\eqref{supp:eq:JC_polaritons}, the matrix elements for nonvacuum
final states are
\begin{align}
 \bra{n-1,s'}a\ket{n,s}&=\frac{\sqrt n+ss'\sqrt{n-1}}{2},\quad n\geq2,\\
 \bra{n-1,s'}\sigma^-\ket{n,s}&=\frac{s}{2},\quad n\geq2,\\
 \bra{n-2,s'}a^2\ket{n,s}&=\frac{\sqrt{n(n-1)}+ss'\sqrt{(n-1)(n-2)}}{2},\quad n\geq3,\\
 \bra{n,s'}n^c\ket{n,s}&=\frac{n+ss'(n-1)}{2},\quad n\geq1.
 \label{eq:S8_density_matrix}
\end{align}
The vacuum endpoints are $\bra{0}a\ket{1,s}=1/\sqrt2$,
$\bra{0}\sigma^-\ket{1,s}=s/\sqrt2$, and
$\bra{0}a^2\ket{2,s}=1$; the photon density annihilates the vacuum.
Creation-operator matrix elements follow by Hermitian conjugation.
The occupied-doublet off-diagonal density matrix element is $1/2$.

\subsection{Degenerate perturbation theory in three number sectors}
\label{subsec:S8_degenerate}

In sectors $N=L+j$, $j=0,\pm1$, the lowest subspaces (projectors $\Pi_j$) contain the Mott product $\ket M$, single doublon $\ket{p_i}$ or single hole $\ket{h_i}$ states. Their unperturbed energies are $0,U,0$, respectively. Translation diagonalizes the defect Hamiltonians:
\begin{equation}
 \ket{\psi_0}=\ket{M},\qquad
 \ket{\psi_+}=L^{-1/2}\sum_i\ket{p_i},\qquad
 \ket{\psi_-}=L^{-1/2}\sum_i\ket{h_i}.
\end{equation}
The defect hopping matrix elements are $-g_l(1+\sqrt2)/4$ and $-g_l/2$; the band minima are at zero momentum to first order. The density term is constant in each subspace and pair exchange has no first-order matrix elements there. Thus
\begin{align}
 E_0^{(1)}&=LV_d,\\
 E_+^{(1)}&=(L+4)V_d-\frac{1+\sqrt2}{2}g_l,\\
 E_-^{(1)}&=(L-2)V_d-g_l.
\end{align}
The charge gap is $\Delta_c=E_++E_--2E_0$, which yields
\begin{equation}
 \Delta_c^{[1]}=U-\frac{3+\sqrt2}{2}g_l+2V_d.
 \label{eq:S8_first}
\end{equation}
Translation also diagonalizes the second-order defect Hamiltonian, giving
\begin{equation}
 E_j^{(2)}=-\sum_{\mu\notin\Pi_j}
 \frac{|\bra{\mu}W\ket{\psi_j}|^2}{E_\mu^{(0)}-E_j^{(0)}}.
 \label{eq:S8_second}
\end{equation}
All excluded intermediate states have positive denominators. At $g_l=0$ local parity prevents mixing of distinct single-defect locations; their diagonal corrections coincide by translation.

\subsection{Explicit lower-polariton result and interference}
\label{subsec:S8_LP}

Define the four positive amplitudes
\begin{align}
 a_h&=t_2k_1=\frac{2+\sqrt2}{4}, &
 b_h&=t_1k_2=\frac{1}{2\sqrt2},\\
 d_h&=t_3k_1=\frac{\sqrt3+\sqrt2}{2\sqrt2}, &
 p_h&=q_2q_3=\frac{\sqrt6+\sqrt2}{2}.
\end{align}
The Mott energy correction is $-Lg_l^2(a_h^2+b_h^2)/U$. Background particle--hole processes cancel in the gap except for defect-modified and interfering paths, yielding
\begin{equation}
 \frac{4g_l^2}{U}(a_h^2+b_h^2-a_hb_h).
 \label{eq:S8_background}
\end{equation}
The remaining lower-branch intermediate states are configurations with
one triply occupied site and an adjacent empty site in the particle
sector.  Their excitation cost above the one-doublon subspace is
\begin{equation}
 D_3=e_{3,-}-e_{2,-}=g_r(1+\sqrt2-\sqrt3).
\end{equation}
For a given intermediate configuration, both a single transfer from
one initial doublon location and a pair transfer from the other initial
location contribute to its amplitude.  For the two bond orientations
the amplitudes before the $L^{-1/2}$ normalization are
$-g_ld_h+V_pp_h$ and $-g_lb_h+V_pp_h$, respectively.
Summing over locations gives
\begin{equation}
 -\frac{(g_ld_h-V_pp_h)^2+(g_lb_h-V_pp_h)^2}{D_3}.
 \label{eq:S8_triplon}
\end{equation}
The negative single-transfer and positive pair amplitudes interfere, yielding a positive mixed term and a negative pure-pair term. The diagonal projected density operator contributes no second-order correction.

Combining Eqs.~\eqref{eq:S8_first}, \eqref{eq:S8_background} and
\eqref{eq:S8_triplon}, we obtain
\begin{align}
 \Delta_c^{\rm LP}={}&U-\frac{3+\sqrt2}{2}g_l+2V_d
 +\frac{4(a_h^2+b_h^2-a_hb_h)}{U}g_l^2\notag\\
 &-\frac{(d_hg_l-p_hV_p)^2+(b_hg_l-p_hV_p)^2}{D_3}
 +O(\lambda^3/g_r^2),
 \label{eq:S8_gap_LP}
\end{align}
where $\lambda=\max(g_l,|V_d|,|V_p|)$.  The coefficient of
$g_lV_p/g_r$ is $2p_h(d_h+b_h)/(D_3/g_r)=8.302861\ldots$.
The coefficient of $V_p^2/g_r$ is $-2p_h^2/(D_3/g_r)=-10.941819\ldots$.
For positive $V_p$, the second-order pair-induced gap correction is
positive if $g_l/V_p>p_h/(d_h+b_h)\simeq1.318$; this criterion is an
asymptotic sign criterion away from the cancellation line, not a phase boundary.

\subsection{Enumeration of microscopic virtual states}
\label{subsec:S8_enumeration}

For reproducibility, enumerate local product eigenstates $(n_i,s_i)$ (one vacuum label). Apply the following pairs of operators to every oriented bond of each component of $\ket{\psi_j}$:
\begin{equation}
 (a_i,\sigma_{i+1}^+),\quad(a_i^\dagger,\sigma_{i+1}^-),\quad
 (4n_i^c,n_{i+1}^c),\quad(a_i^2,a_{i+1}^{\dagger2}),\quad
 (a_i^{\dagger2},a_{i+1}^2).
\end{equation}
Sum over allowed final branches with the matrix elements of Sec.~\ref{subsec:S8_matrix}, weighted by the initial coefficient ($1$ or $L^{-1/2}$). Accumulate amplitudes into $\bm w_{j\mu}$ in the order $(T,D,R)$ before squaring. Exclude $\Pi_j$ and, in the projected calculation, all configurations containing upper polaritons.

Let $\delta=(E_\mu^{(0)}-E_j^{(0)})/g_r$.  Define the symmetric matrix
\begin{equation}
 M_{ab}(\delta)=\sum_{j=0,\pm1}c_j
 \sum_{\substack{\mu\notin\Pi_j\\(E_\mu^{(0)}-E_j^{(0)})/g_r=\delta}}
 (w_{j\mu})_a(w_{j\mu})_b,
 \qquad c_0=-2,\quad c_{+1}=c_{-1}=1.
 \label{eq:S8_group_matrix}
\end{equation}
The complete second-order charge correction is
\begin{equation}
 \Delta_c^{(2)}=-\frac1{g_r}\sum_\delta
 \frac{\bm z^\mathsf{T} M(\delta)\bm z}{\delta},
 \qquad \bm z=(g_l,V_d,V_p)^\mathsf{T}.
 \label{eq:S8_group_sum}
\end{equation}
For $L\geq6$ the extensive background cancels. Table~\ref{tab:S8_groups} gives the remaining groups using $r=\sqrt2,s=\sqrt3$; mixed polynomial coefficients include twice the off-diagonal entries. Negative diagonal entries are possible because the gap subtracts twice the Mott energy.

\begin{table}[htbp]
\caption{Grouped numerator matrices of Eq.~\eqref{eq:S8_group_matrix}.
The first two rows contain only lower-polariton intermediate states;
all subsequent rows contain at least one upper polariton.  The notation
$r=\sqrt2$, $s=\sqrt3$ is used, and $M_{DR}=0$ for all rows.}
\label{tab:S8_groups}
\begin{ruledtabular}
\begin{tabular}{ccccccc}
$\delta$ & branch & $M_{TT}$ & $M_{TD}$ & $M_{TR}$ & $M_{DD}$ & $M_{RR}$\\
\hline
$2-r$ & LP & $-(3+r)/2$ & $0$ & $0$ & $0$ & $0$\\
$1+r-s$ & LP & $(3+rs)/4$ & $0$ & $-1-s/2-(rs+r)/4$ & $0$ & $4+2s$\\
$2$ & UP & $7/8$ & $-2r$ & $0$ & $10$ & $0$\\
$2r$ & UP & $1/4$ & $1$ & $0$ & $4$ & $0$\\
$2+r$ & UP & $(-7+3r)/4$ & $0$ & $0$ & $0$ & $0$\\
$4$ & UP & $0$ & $0$ & $0$ & $-4$ & $0$\\
$1+r+s$ & UP & $(3-rs)/4$ & $0$ & $-1-r/4+rs/4+s/2$ & $0$ & $4-2s$\\
$2+2r$ & UP & $(3-2r)/8$ & $0$ & $0$ & $2$ & $0$
\end{tabular}
\end{ruledtabular}
\end{table}

For example, the second row is the triply occupied lower-branch
intermediate state in Eq.~\eqref{eq:S8_triplon}, with
$M_{TT}=d_h^2+b_h^2$, $M_{TR}=-p_h(d_h+b_h)$ and
$M_{RR}=2p_h^2$.  Its upper-branch counterpart has energy denominator
$1+r+s$ and appears in the seventh row.  The off-diagonal density
matrix element in Eq.~\eqref{eq:S8_density_matrix} accounts for the
additional $M_{TD}$ and $M_{DD}$ terms.  There is no density--pair
cross term because those two operators cannot connect the selected
lowest subspaces to the same excluded configuration.

Substitution into Eq.~\eqref{eq:S8_group_sum} and simplification gives
\begin{align}
 \Delta_c^{\rm micro}={}&U-\frac{3+\sqrt2}{2}g_l+2V_d\notag\\
 &+\frac1{g_r}\left[\left(3-\frac{9\sqrt2}{8}\right)g_l^2
 +\frac{3\sqrt2}{2}g_lV_d+(4+3\sqrt2)g_lV_p\right.\notag\\
 &\hspace{5em}\left.-(3+2\sqrt2)V_d^2-(4+5\sqrt2)V_p^2\right]
 +O(\lambda^3/g_r^2).
 \label{eq:S8_gap_micro}
\end{align}
The mixed coefficient differs by only $0.73\%$ from the projected result. The microscopic second-order pair correction changes sign at
\begin{equation}
 \frac{g_l}{V_p}=\frac{4+5\sqrt2}{4+3\sqrt2}\simeq1.343,
\end{equation}
close to the projected value.  Higher orders can change the sign near
this cancellation.  Neither ratio is a BKT phase boundary.

\subsection{Exact-diagonalization check of the expansion}
\label{subsec:S8_EDcheck}

\begin{figure}[htbp]
\centering
\IfFileExists{FigS1_strong_coupling_validation.pdf}{%
 \includegraphics[width=0.94\textwidth]{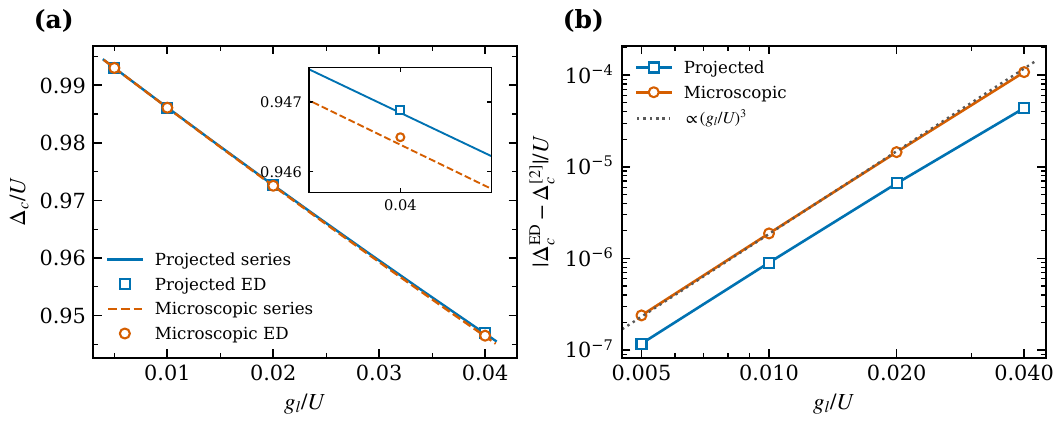}%
}{%
 \fbox{\parbox[c][0.32\textwidth][c]{0.90\textwidth}{\centering
 Figure S1 placeholder\\[3pt]\texttt{FigS1\_strong\_coupling\_validation.pdf}}}%
}
\caption{Strong-coupling charge-gap validation for six-cell rings along
$V_d=V_p=0.4g_l$. (a) ED points and second-order analytical curves for
the projected and microscopic models. (b) Absolute residual
$|\Delta_c^{\rm ED}-\Delta_c^{[2]}|/U$ on logarithmic axes; the dotted
line is a reference cubic power law, not a fit.  The near agreement in
(a) and the decreasing residual in (b) test the expansion in its
weak-coupling regime only.}
\label{fig:S1_sc_check}
\end{figure}

Figure~\ref{fig:S1_sc_check} compares the analytical expansion with $L=6$ ED along $V_d=V_p=0.4g_l$. Separate single-channel and atomic-limit checks also reproduce the perturbative coefficients. The residual decreases approximately cubically.

The intermediate-coupling scan at $g_l/U=1.2$ is outside this expansion's controlled regime.
\section{Virtual upper-polariton corrections and microscopic ED}
\label{sec:supp_micro}

\subsection{Second-order Schrieffer--Wolff construction}
\label{subsec:S9_SW}

The direct projection of Sec.~\ref{supp:projection} preserves all
matrix elements within $P=P_-$, but is distinct from eliminating the
complement $Q_-=1-P$.  Write $H=H_{\rm JC}^{(0)}+W$ with
Eq.~\eqref{eq:S8_pert}.  Split $W=W_{\rm diag}+W_{\rm off}$ into parts
block diagonal and off diagonal with respect to $P,Q_-$.  For separated
unperturbed configurations an anti-Hermitian, block-off-diagonal
generator $S$ satisfying $[S,H_{\rm JC}^{(0)}]=-W_{\rm off}$ removes
first-order interbranch mixing from $e^SHe^{-S}$.  In the unperturbed
basis,
\begin{equation}
 S_{\alpha\mu}=\frac{W_{\alpha\mu}}{E_\alpha^{(0)}-E_\mu^{(0)}},
 \qquad S_{\mu\alpha}=-S_{\alpha\mu}^*,
 \qquad \alpha\in P,\ \mu\in Q_-.
\end{equation}
Through second order the retained block is
$PHP+\tfrac12P[S,W_{\rm off}]P$, since $P[S,W_{\rm diag}]P=0$.
Therefore
\begin{align}
 (\delta H^{(2)})_{\alpha\beta}={}&-\frac12\sum_{\mu\in Q_-}
 W_{\alpha\mu}W_{\mu\beta}\notag\\
 &\times\left[\frac1{E_\mu^{(0)}-E_\alpha^{(0)}}
 +\frac1{E_\mu^{(0)}-E_\beta^{(0)}}\right].
 \label{eq:S9_SW}
\end{align}
The denominators preserve Hermiticity. The local branch splitting does not imply a uniform many-body gap; near resonances this elimination is not controlled. The microscopic ED below retains both branches directly.

\subsection{Explicit density-channel correction and single-excitation band}
\label{subsec:S9_SW_examples}

Let $f(N)=N-\tfrac12+\tfrac12X^{00}=\mathcal Q/2$, the projected photon
number.  Density interactions preserve the excitation number on each
cell.  Consequently the $V_d^2$ part of Eq.~\eqref{eq:S9_SW} is diagonal
in the lower-polariton occupation basis.  There are two types of
intermediate states.  Flipping a single occupied cell to its upper
branch gives a coherent amplitude $2V_d[f(N_{i-1})+f(N_{i+1})]$ from
the two adjacent bonds, with energy cost $2g_r\sqrt{N_i}$.  Flipping
both occupied cells on a bond gives amplitude $V_d$ and costs
$2g_r(\sqrt{N_i}+\sqrt{N_{i+1}})$.  Hence
\begin{align}
 \delta H^{(2)}_{DD}={}&-\frac{2V_d^2}{g_r}
 \sum_{i:N_i>0}\frac{[f(N_{i-1})+f(N_{i+1})]^2}{\sqrt{N_i}}\notag\\
 &-\frac{V_d^2}{2g_r}\sum_{\substack{i:N_i>0\\N_{i+1}>0}}
 \frac1{\sqrt{N_i}+\sqrt{N_{i+1}}}.
 \label{eq:S9_density_SW}
\end{align}
The sums vanish when a denominator contains an empty cell as indicated. The first term includes a three-cell interaction. At unit filling the atomic correction per cell is $-9V_d^2/(4g_r)$, not an error bound for the liquid.

A second illustration comes from the bare MCJC one-excitation sector.
With the cell spacing set to one the Bloch matrix in the photon--qubit
basis is
\begin{equation}
 H(k)=\begin{pmatrix}
 \omega & g_r+g_l e^{ik}\\ g_r+g_l e^{-ik}&\omega
 \end{pmatrix}.
\end{equation}
Its exact energies are
\begin{equation}
 E_\pm(k)=\omega\pm\sqrt{g_r^2+g_l^2+2g_rg_l\cos k}.
\end{equation}
In contrast, the directly projected lower band has
$E_-^{\rm LP}(k)=\omega-g_r-g_l\cos k$.  The second-order expansion of
the exact lower energy is
\begin{equation}
 E_-(k)=E_-^{\rm LP}(k)-\frac{g_l^2}{2g_r}\sin^2 k
 +O(g_l^3/g_r^2).
\end{equation}
This induces a diagonal shift $-g_l^2/(4g_r)$ and positive next-nearest-neighbor hopping $g_l^2/(8g_r)$. The exact-to-projected curvature ratio is $g_r/(g_r+g_l)\simeq0.587$ at $g_l/U=1.2$. The local scales $(g_l/2)/(2g_r)\simeq0.176$ and $V/(2g_r)\simeq0.009$--$0.015$ for $V/U=0.03$--$0.05$ are indicative only. Neither these ratios nor the one-particle dispersion determine the finite-density stiffness.

\subsection{Microscopic basis, projection checks, and observables}
\label{subsec:S9_basis}

The microscopic calculations retain the ideal compensated, resonant
rotating-wave Hamiltonian of the main text.  In each sector $N$, use the
basis
\begin{equation}
 \ket{m_1,q_1;\ldots;m_L,q_L},\qquad m_i\geq0,\quad q_i\in\{0,1\},
 \qquad \sum_i(m_i+q_i)=N,
\end{equation}
where $m_i$ is the photon occupation and $q_i$ is the qubit excitation.
There is no additional local cutoff in these microscopic calculations;
$m_i\leq N$ follows from number conservation.  The basis dimension is
\begin{equation}
 \mathcal D_{L,N}=\sum_{k=0}^{\min(L,N)}\binom{L}{k}\binom{N-k+L-1}{L-1}.
\end{equation}
At unit filling the dimensions for $L=4,6,8$ are $192,5336,157184$ (projected with $n_{\max}=5$: $35,456,6147$). The microscopic JC matrix elements use photon ladder factors and qubit flips. The pair-transfer amplitude is $V_p\sqrt{m_i(m_i-1)(m_{i+1}+1)(m_{i+1}+2)}$, and the density term is $4V_d\sum_i m_im_{i+1}$. The shifted local term is $g_rN+g_r\sum_i(a_i^\dagger\sigma_i^-+\hc)$. Sparse Hermitian eigensolver residuals for the recorded unit-filled scans are below $3\times10^{-10}U$.
For an explicit projection check, the isometry $J$ maps each projected
configuration to the corresponding tensor product of local lower JC
states in the microscopic basis.  On matched, unrestricted fixed-number
spaces we verified the matrices $J^\dagger H_{\rm JC}^{(0)}J$,
$J^\dagger TJ$, $J^\dagger DJ$, and $J^\dagger RJ$ against the independently
constructed projected operators.  The largest absolute entrywise
discrepancy over the recorded $L=4,6,8$ checks is $7.11\times10^{-15}$ in
units with $U=1$ (or dimensionless for $T,D,R$).  This checks the algebra
of direct projection; it does not imply equality of the unprojected
and projected ground states.

The microscopic local excitation number is
$\hat{\mathcal N}_i=m_i+q_i$ (only its sum over cells is conserved), so the structure factor uses precisely the
same normalization as Eq.~\eqref{eq:S4_structure_factor}.  In particular,
\begin{equation}
 K_S(L)=\left\langle\left|\sum_i e^{2\pi i i/L}
 (\hat{\mathcal N}_i-1)\right|^2\right\rangle.
\end{equation}
The local upper-branch fraction and the weight of the entire lower
manifold are
\begin{align}
 p_+&=\frac1L\sum_i\langle P_{+,i}\rangle,
 &P_{+,i}&=\sum_{n\geq1}\ket{n,+}_i\bra{n,+},\\
 W_-&=\langle P_-\rangle=\|J^\dagger\psi\|^2.
\end{align}
Here $J$ in the weight calculation includes all allowed lower-branch
occupations.  In each occupied local JC doublet, $P_{+,i}$ is the
matrix with every entry $1/2$, and it vanishes on the vacuum.
The two observables are distinct: $p_+$ measures a local population,
whereas $W_-$ is the probability of finding no upper polaritons anywhere
on the ring.  In particular, a small $p_+$ need not imply that
$W_-$ approaches unity as $L$ increases.

\subsection{Projection benchmarks and interaction response}
\label{subsec:S9_bench}

\begin{figure}[htbp]
\centering
\includegraphics[width=0.80\textwidth]{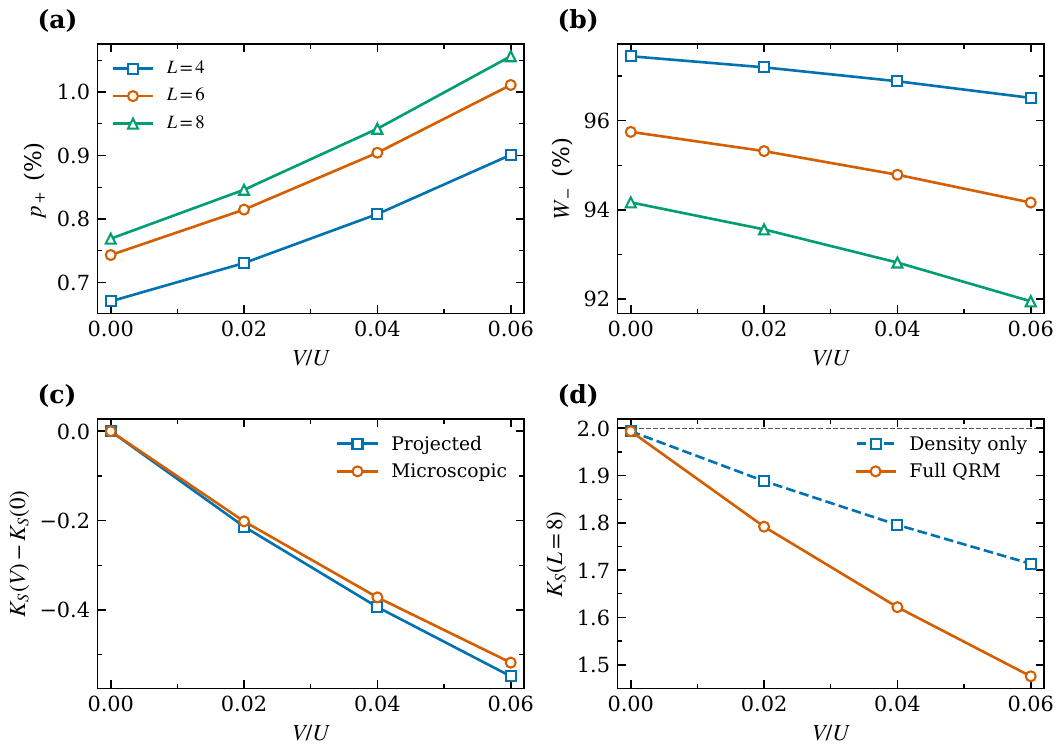}
\caption{Projection diagnostics at $g_l/U=1.2$: (a) local upper-polariton population, (b) total lower-manifold weight, (c) baseline-subtracted $K_S$ for $L=8$, and (d) microscopic density-only and full-QRM comparison for $L=8$. Lines guide the eye.}
\label{fig:S2_projection}
\end{figure}

At $g_l/U=1.2$, the $L=8$ projected and microscopic $K_S$ decrease from $2.3942$ and $1.9937$ to $1.8453$ and $1.4755$ between $V/U=0$ and $0.06$. The reductions differ by $5.6\%$ relative to the projected reduction. The microscopic density-only endpoint is $1.7134$; restoring pair transfer accounts for $45.9\%$ of the total reduction at fixed hopping, distinct from the projected boundary-shift fraction. The local upper population changes from $0.769\%$ to $1.056\%$, while $W_-$ changes from $94.17\%$ to $91.95\%$. Figure~\ref{fig:S2_projection} documents these trends; small branch population is not a bound on errors in collective responses.

\begin{table}[htbp]
\caption{Bare $K_S=2$ crossings and microscopic QRM-driven crossings at $g_l/U=1.4$. All are finite-size values.}
\label{tab:S9_cross}
\begin{ruledtabular}
\begin{tabular}{cccc}
$L$ & $(g_l/U)_{\rm LP}$ & $(g_l/U)_{\rm micro}$ & $(V/U)_{\rm micro}$\\
\hline
4 & 0.943733 & 1.104267 & 0.032815\\
6 & 0.897038 & 1.123876 & 0.016965\\
8 & 0.904825 & 1.211284 & 0.008166\\
\end{tabular}
\end{ruledtabular}
\end{table}

The bare microscopic crossings in Table~\ref{tab:S9_cross} move away from the literature thermodynamic estimate $0.988$ over the studied sizes. At $g_l/U=1.2$, microscopic $K_S$ for $L=8$ is already below two at $V=0$. At $g_l/U=1.4$, the interaction-driven pseudocrossing moves from $V/U=0.032815$ to $0.008166$ between $L=4$ and $8$. This pronounced drift suggests a smaller interaction scale for suppressing the liquid than in the projected model, but does not distinguish a small nonzero thermodynamic threshold from a vanishing one. At $V/U=0.06$, no microscopic $K_S=2$ crossing is bracketed by the sampled hoppings for $L=6,8$, even including discrete samples beyond $g_l=g_r$ (Sec.~\ref{subsec:symmetric_scan}). The projected boundary displacement is therefore not independently verified quantitatively.

To compare interaction responses at a common starting point, we separately tune the bare hopping of each model to $K_S(0)=2.05$ for each $L$ and hold it fixed as $V$ increases. Table~\ref{tab:matched} gives the endpoint comparison. For $L=8$, the reductions are $0.5470$ (LP) and $0.5075$ (microscopic), differing by $7.2\%$ relative to the projected reduction. The starting hoppings differ between the models. The agreement concerns the interaction-induced response at a matched finite-size estimator, not equality of the states or determination of a critical point.

\begin{table}[htbp]
\caption{Matched-baseline comparison. Both models start at $K_S(0)=2.05$; the final columns are at $V/U=0.06$.}
\label{tab:matched}
\begin{ruledtabular}
\begin{tabular}{ccccc}
$L$ & $(g_l/U)_{\rm LP}$ & $(g_l/U)_{\rm micro}$ & $K_S^{\rm LP}$ & $K_S^{\rm micro}$\\
\hline
4 & 0.98968 & 1.19133 & 1.75824 & 1.78779\\
6 & 0.93078 & 1.20917 & 1.59084 & 1.62525\\
8 & 0.93497 & 1.31495 & 1.50302 & 1.54253\\
\end{tabular}
\end{ruledtabular}
\end{table}

\subsection{Independent phase and density response coefficients}
\label{subsec:S9_hydro}

The microscopic single- and pair-transfer terms acquire $e^{i\Phi/L}$ and $e^{2i\Phi/L}$, respectively (opposite phases for their conjugates). The local JC and density terms are unchanged. With cell spacing one,
\begin{align}
 A_L&=\pi\rho_s=\pi L E_0''(0),\\
 B_L&=\frac{1}{\pi\kappa_L}=\frac{L\Delta_c(L)}{\pi},\\
 K_{\rm hydro}(L)&=\sqrt{A_L/B_L}.
 \label{eq:S9_hydro}
\end{align}
For even, smooth $E_0(\Phi)$ near zero twist,
\begin{equation}
 A_L(h)=\frac{2\pi L}{h^2}[E_0(h)-E_0(0)].
\end{equation}
Using $h=0.02$ and $h/2=0.01$, Richardson extrapolation $A_L=[4A_L(h/2)-A_L(h)]/3$ removes the leading step error. For $L=6$ the two unextrapolated estimates differ by less than $8\times10^{-6}U$ along the plotted cut. $B_L$ is evaluated from the three neighboring number sectors.

\begin{figure}[htbp]
\centering
\includegraphics[width=0.88\textwidth]{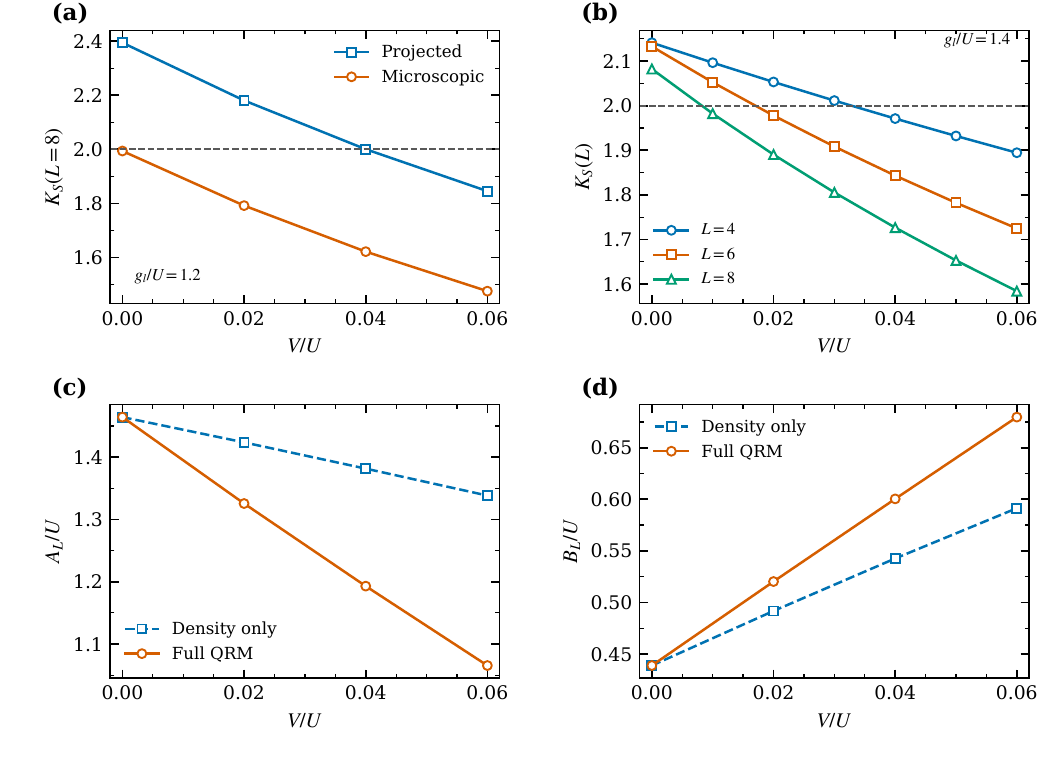}
\caption{Microscopic validation. (a) Projected and microscopic $K_S$ for $L=8$ at $g_l/U=1.2$. (b) Microscopic $K_S$ for $L=4,6,8$ at $g_l/U=1.4$. (c) Phase response and (d) density response for $L=6$ at $g_l/U=1.2$, including the density-only control. The dashed lines mark $K_S=2$; these are finite-size diagnostics.}
\label{fig:microscopic_validation}
\end{figure}

\begin{table}[htbp]
\caption{Microscopic responses at $g_l/U=1.2$. Full QRM at the indicated interaction strengths and density-only endpoint ($V_p=0$). At $V=0$ both channels coincide.}
\label{tab:S9_hydro}
\begin{ruledtabular}
\begin{tabular}{cccccc}
$L$ & $V/U$ & channel & $A_L/U$ & $B_L/U$ & $K_S$\\
\hline
4 & 0.00 & full & 1.53473 & 0.42707 & 2.05454\\
4 & 0.02 & full & 1.41776 & 0.49602 & 1.96032\\
4 & 0.04 & full & 1.30767 & 0.56117 & 1.87328\\
4 & 0.06 & full & 1.20307 & 0.62242 & 1.79292\\
4 & 0.06 & density & 1.45101 & 0.55723 & 1.95145\\
6 & 0.00 & full & 1.46420 & 0.43876 & 2.04507\\
6 & 0.02 & full & 1.32550 & 0.52024 & 1.88183\\
6 & 0.04 & full & 1.19294 & 0.60042 & 1.74164\\
6 & 0.06 & full & 1.06547 & 0.67975 & 1.61964\\
6 & 0.06 & density & 1.33828 & 0.59137 & 1.82548\\
8 & 0.00 & full & 1.41644 & 0.45000 & 1.99374\\
8 & 0.02 & full & 1.25672 & 0.54381 & 1.79188\\
8 & 0.04 & full & 1.10103 & 0.64058 & 1.62166\\
8 & 0.06 & full & 0.95002 & 0.74110 & 1.47552\\
8 & 0.06 & density & 1.25143 & 0.62471 & 1.71340\\
\end{tabular}
\end{ruledtabular}
\end{table}

For every size in Table~\ref{tab:S9_hydro}, $A_L$ decreases and $B_L$ increases monotonically at the sampled full-QRM strengths. Between $V/U=0$ and $0.06$, the respective reductions in $A_L$ are $21.6\%$, $27.2\%$, and $32.9\%$, while the increases in $B_L$ are $45.7\%$, $54.9\%$, and $64.7\%$ for $L=4,6,8$. Both channels affect both coefficients: the density-only endpoint also has smaller $A_L$ and larger $B_L$ than the bare model, and restoring pair exchange further decreases $A_L$ and $K_S$ and increases $B_L$ at all three sizes. The signs agree with the leading continuum mechanism of Secs.~\ref{subsec:S3_Q_density} and \ref{subsec:S3_pair}, but the data measure the full responses rather than isolating the individual matching amplitudes $Z_Q$ and $C_0$. In particular, $B_L$ is a finite-size charge response, not a thermodynamic Gaussian stiffness inside a gapped phase.

\subsection{Candidate twisted-boundary level-spectroscopy diagnostic}
\label{subsec:level_spectroscopy}

The Gaussian dimensions of a winding-$m$, charge-$n$ excitation are
\begin{equation}
 x_{m,n}=Km^2+\frac{n^2}{4K}.
\end{equation}
The charge-two and half-winding dimensions are $1/K$ and $K/4$, equal at $K=2$. Motivated by twisted-boundary level spectroscopy, we compare
\begin{align}
 \Delta_2&=\tfrac12[E_0(N+2,0)+E_0(N-2,0)]-E_0(N,0),\\
 \Delta_{\rm tw}&=E_0(N,\pi)-E_0(N,0),\qquad F_L=\Delta_{\rm tw}-\Delta_2.
\end{align}
The uniform gauge uses the same single- and pair-transfer phases as above. The candidate crossing $F_L=0$ is evaluated in the zero-cell-momentum sector, without imposing reflection symmetry. Selected $L=4,6$ cases agree with unrestricted spectra and boundary-bond gauge calculations to numerical precision. The proper asymptotic BKT multiplet assignment has not been established in the full MCJC model; we therefore use this only as a supplementary diagnostic.

\begin{table}[htbp]
\caption{Projected candidate $F_L=0$ crossings in $g_l/U$. A dash denotes no bracket in the sampled interval. The $L=10$ endpoint exceeds $g_r/U\simeq1.7071$ and is not a controlled microscopic prediction.}
\label{tab:level_cross}
\begin{ruledtabular}
\begin{tabular}{cccc}
$V/U$ & $L=6$ & $L=8$ & $L=10$\\
\hline
0.00 & 1.140222 & 1.137500 & 1.136389\\
0.02 & 1.356399 & 1.352482 & 1.350753\\
0.04 & 1.579325 & 1.574418 & 1.572212\\
0.06 & --- & --- & 1.798642\\
\end{tabular}
\end{ruledtabular}
\end{table}

The projected crossings shift systematically with $V$ but differ from the $K_S=2$ locations. For the full microscopic model, scans of $L=4,6,8$ over $0.4\leq g_l/U\leq g_r/U$ at $V/U=0,0.01,0.02,0.04,0.06$ found no sign change of $F_L$ among the sampled points, including at $V=0$. For example, at $L=8$, $g_l/U=1.4$, $V=0$, $\Delta_2/U=0.337705$ and $\Delta_{\rm tw}/U=0.213717$; at $V/U=0.06$ these are $0.500891$ and $0.126159$. Thus the candidate diagnostic supports the direction of the response but does not independently locate a microscopic BKT boundary. No thermodynamic extrapolation is made.

\subsection{Microscopic suppression at the symmetric MCJC point}
\label{subsec:symmetric_scan}

To examine the suppression of the liquid without the local lower-polariton approximation, we evaluate $K_S$ for the full resonant photon--qubit Hamiltonian at $g_l=g_r$, i.e., $g_l/U=1+1/\sqrt{2}$. The calculation uses the fixed-number basis of Sec.~\ref{subsec:S9_basis}, with translation-orbit reduction to zero cell momentum for the archived scan. The same cell occupation is used throughout, including when $g_l>g_r$. Table~\ref{tab:symmetric_KS} gives the results for the five sampled interaction strengths.

\begin{table}[htbp]
\caption{Microscopic $K_S$ at the symmetric MCJC point $g_l=g_r$, for the full QRM ($V_d=V_p=V$) at unit filling. The listed values are also the maxima among the 13 sampled hoppings on the $g_l\leq g_r$ side, at each size and interaction strength. They are not thermodynamic Luttinger parameters.}
\label{tab:symmetric_KS}
\begin{ruledtabular}
\begin{tabular}{cccc}
$V/U$ & $L=4$ & $L=6$ & $L=8$\\
\hline
0.00 & 2.227096 & 2.210078 & 2.152940\\
0.01 & 2.187013 & 2.136845 & 2.061432\\
0.02 & 2.148119 & 2.068360 & 1.976754\\
0.04 & 2.073750 & 1.943616 & 1.824275\\
0.06 & 2.003697 & 1.832521 & 1.689990\\
\end{tabular}
\end{ruledtabular}
\end{table}

For each $V/U=0,0.01,0.02,0.04,0.06$, the hopping grid in units of $U$ comprises 0.4, 0.55, 0.7, 0.85, $0.579g_r/U$, 1.05, 1.15, 1.2, 1.3, 1.4, 1.5, 1.6, and $g_r/U$. At every size and interaction strength, the symmetric point gives the largest sampled $K_S$ on this grid. At $V/U=0.06$, all sampled values are below two for $L=6,8$, whereas the symmetric-point estimator remains slightly above two for $L=4$.

Additional microscopic points at $V/U=0.06$ and $g_l/U=1.8,2.0,2.2,2.5,3.0,4.0$ also remain below two for $L=6,8$. The largest values on this additional grid are $1.959901$ at $g_l/U=3.0$ for $L=6$ and $1.781326$ at $g_l/U=2.5$ for $L=8$. Thus $g_l=g_r$ does not maximize the estimator over the extended grid. The reduction of the region with $K_S>2$ is a finite-size indication of a narrowing liquid window; unsampled crossings, strong finite-size drift and competing phases are not excluded. Neither these results nor the spectral diagnostic in Sec.~\ref{subsec:level_spectroscopy} establish the disappearance of a thermodynamic gapless phase.